\documentclass[twocolumn]{openjournal}

\usepackage{amsmath}
\usepackage{booktabs}
\usepackage{multirow}
\usepackage{xspace}
\usepackage[colorlinks,allcolors=blue]{hyperref}
\usepackage{orcidlink}
\usepackage{etoolbox}
\usepackage{needspace}

\makeatletter
\let\oj@makecaption\@makecaption
\long\def\@makecaption#1#2{%
  \if\csname ftype@\@captype\endcsname 2
    \noindent\begin{minipage}{0.9999\linewidth}\footnotesize{\scshape #1.---}\,#2\par\medskip\end{minipage}\par
  \else\oj@makecaption{#1}{#2}\fi}
\pretocmd{\section}{\if@nobreak\else\needspace{6\baselineskip}\fi}{}{\GenericError{}{section patch failed}{}{}}
\pretocmd{\subsection}{\if@nobreak\else\needspace{5\baselineskip}\fi}{}{\GenericError{}{subsection patch failed}{}{}}
\makeatother

\let\msun\relax
\let\Msun\relax
\newcommand{\msun}{\ensuremath{\,M_\odot}\xspace}
\newcommand{\Msun}{\ensuremath{M_\odot}}
\newcommand{\dchi}{\ensuremath{\Delta\chi^2_{\rm orbit}}}
\newcommand{\mtwomin}{\ensuremath{M_{2,\rm min}}}
\newcommand{\gaiabh}{\texttt{gaiabh}}
\newcommand{\zenodoDOI}{10.5281/zenodo.24693815}%
\newcommand{\zenodoDOIvtwo}{10.5281/zenodo.25933792}

\shorttitle{Mass limits from partial Gaia orbits}
\shortauthors{\c{C}etin}

\begin{document}

\title{Conservative dark-companion mass limits from partial astrometric orbits: a calibrated search strategy for
\textit{Gaia} DR4}

\author{Doruk \c{C}etin\,\orcidlink{0009-0001-0143-9950}}
\affiliation{Ayd{\i}n Lisesi (Ayd{\i}n High School), Ayd{\i}n, T\"urkiye}
\email{dorukcetinpc@gmail.com}

\begin{abstract}
Black holes orbiting stars with $P\approx2000$--$20\,000$\,d, 1--10 times the 66-month \textit{Gaia} DR4
baseline, show only part of their orbit. I turn a star's epoch astrometry
into a \emph{conservative} 95\% lower limit on a dark companion's mass. The method profiles the likelihood over
a grid of orbital shapes, certifies the smallest photocentre orbit of each shape with a Frank--Wolfe
dual bound, and uses conservative parallaxes and primary masses. Limits are given only above a
look-elsewhere threshold, $\dchi\geq53$ (per-star false-alarm probability $\lesssim10^{-6}$ for Gaussian noise, extrapolated). In
Gaussian-noise simulations the limit exceeds the true
mass for 1.9\% of the candidates, but for 7\% of those with $\dchi<1000$. For \textit{Gaia}~BH3 (pre-DR4 data) it is
$30.8\msun$ ($28.8\msun$ with the DR4-run settings; published $32.7\pm0.8\msun$, $31.1\pm0.6\msun$ in DR4).
It can fail if a close neighbour is unmodelled (Gaia~BH42: $30.3$, published $17.2\msun$).
With $10^6$ downloads, RUWE ranking keeps 27--36\% of the detectable systems of population models within 3\,kpc. For the \citet{Mapelli2026}
populations a complete $G<17$ search yields, with Gaussian noise, $\sim10$ candidates for unreduced
and $\sim10^3$ for fallback-reduced natal kicks (normalisation uncertain tenfold or more). Method and rules were archived before DR4
(doi:\zenodoDOI). On DR4 the pre-registered noise gate stopped the search before any fit: in a random
control sample, transits beyond $4\sigma$ of the star's own scatter are $\sim11$ times more frequent than modelled.
In 2399 random stars the archived rules leave 9 false candidates at $\dchi\ge68.7$ and 1--4 at empirical ones. Requiring
a best period above 400\,d leaves none. For orbits injected into sign-randomised DR4 residuals
the limit exceeds the true mass in 4 of 263 candidates (3 of 100 at $P\ge2000$\,d). A separate search of 76\,411 targets with stricter rules recovers Gaia~BH26 and adds no candidate (completeness 7\%).
\end{abstract}


\maketitle

\section{Introduction}\label{sec:intro}

Before DR4, \textit{Gaia} \citep{GaiaPrusti2016,GaiaVallenari2023} astrometry had revealed three dormant stellar-mass black holes:
Gaia~BH1 \citep{ElBadry2023BH1}, Gaia~BH2 \citep{ElBadry2023BH2} and Gaia~BH3 \citep{Panuzzo2024}, the last one in
pre-release DR4 epoch data during validation. All three orbit ordinary stars at au-scale separations, and population
models predict that many more such systems exist in the Milky Way
\citep{Chawla2022,Nagarajan2025,Chawla2025,Mapelli2026,MarinPina2026}. Forecasts made before DR3 differed by orders
of magnitude, chiefly through binary-evolution assumptions such as common-envelope efficiency, natal kicks and the
progenitor--remnant mass relation, and through the adopted detection criterion
\citep{MashianLoeb2017,Breivik2017,Yamaguchi2018,Shikauchi2022}.

Long periods are the hardest case. In DR3 the non-single-star (NSS) pipeline searched for orbital solutions only for
periods up to the star's observing baseline divided by 0.6 \citep{Halbwachs2023}; longer periods were described, if
at all, by 7- or 9-parameter acceleration models. An acceleration constrains the companion mass poorly, because it
measures roughly $M_2/r^2$: a short-period, low-mass companion near periastron can mimic the acceleration of a
long-period, massive one. In my own test without a detection threshold (Sect.~\ref{sec:dr3dr4}), for a $10\msun$ BH at $P\ge2714$\,d the Bayesian
5th percentile from a DR3-style acceleration solution has a median of 0.24--1.47\msun{} and exceeds $3\msun$ in
at most 20\% of trials. DR4 was expected to go further than DR3: in a preliminary DR4 run (NSS~4.1) the pipeline fitted the
orbit of Gaia~BH3 with data covering about half of its period (\citealt{Panuzzo2024}, Sect.~2.2 and
Appendix~A). The shortest periods studied here therefore overlap with orbital solutions of the \textit{Gaia}
Data Processing and Analysis Consortium (DPAC). In the DR4 black-hole table of DPAC the longest period is that of
Gaia~BH3 (4400\,d) and none exceeds 5000\,d (Sect.~\ref{sec:dr4}). DR4 also lists $3.4$ million acceleration solutions, for binaries
whose period is too long for an orbit, and 551\,418 poorly constrained orbits \citep{Arenou2026}. My method is meant to complement these products.

DR3 already provides companion masses or mass lower limits for astrometric binaries \citep{Arenou2023}.
\citet{Andrews2022} selected neutron-star and BH candidates from DR3 orbital solutions and primary masses, and
\citet{ElBadry2024NS} followed up with radial velocities 21 neutron-star candidates on DR3 orbits of
$P\approx190$--1050\,d whose photocentre orbits are too large for a luminous companion or a close binary. For
incomplete visual-binary orbits, \citet{Lucy2014a} derived masses from the linearity of the Thiele--Innes constants,
and \citet{Lucy2014b} constructed frequentist confidence intervals with coverage tested by simulation. Building on
\citet{Andrews2019}, \citet{Andrews2023} studied partial orbits with a constant-acceleration approximation. They
pointed out that this approximation matters for periods of $1$--$10$ times the mission length and that orbit
solutions could be fitted to evolving accelerations, and they explicitly left a more complete quantitative analysis
out of scope; their demonstration used mock observations. They also noted that an incomplete orbit sets a lower limit on the
companion mass and derived it for a circular orbit with a period of at least twice the mission length. With a population model they predicted $\simeq47$ accelerating
stars with BH companions at $P>5$\,yr, $\simeq15$ of which this limit would identify as compact objects. The limit of this paper
rests on the same idea; it adds eccentric orbits, the full likelihood and a calibrated detection threshold.
\citet{Simon2026} describe acceleration catalogues as a largely unexplored resource, but examined only 11 such stars,
selected for large accelerations both in the plane of the sky and along the line of sight.

Predictions of what an orbit search of DR4 would find in this period range were missing as well. The most detailed DR4 forecast \citep{Nagarajan2025}
simulates DR4 only for $P<7000$\,d, adopts a detection limit of $P\lesssim4000$\,d (``twice the observing
baseline''), and counts as detected only systems that receive an orbital solution, so partial orbits and accelerations
are not counted. For the dynamically formed systems they also fitted acceleration models: under the DR3 cuts no seven-parameter and only one
nine-parameter solution would be published, so they do not regard acceleration solutions as a promising route to dormant BHs. Its dynamical channel also inherits initial periods truncated at $10^{3.5}\approx3160$\,d from
\citet{DiCarlo2024}. For $\sim4000$--$20\,000$\,d there was therefore no published expectation for orbit fits to DR4 before the release.
Isolated-binary models place the detectable BHs at the long-period edge
($P\gtrsim2000$\,d; \citealt{Nagarajan2025}), and recent SEVN (Stellar EVolution for $N$-body) models with low natal
kicks produce a large population at $P>10^4$\,d that DR4 could test \citep{Mapelli2026}.

\begin{figure*}
\centering
\includegraphics[width=\textwidth]{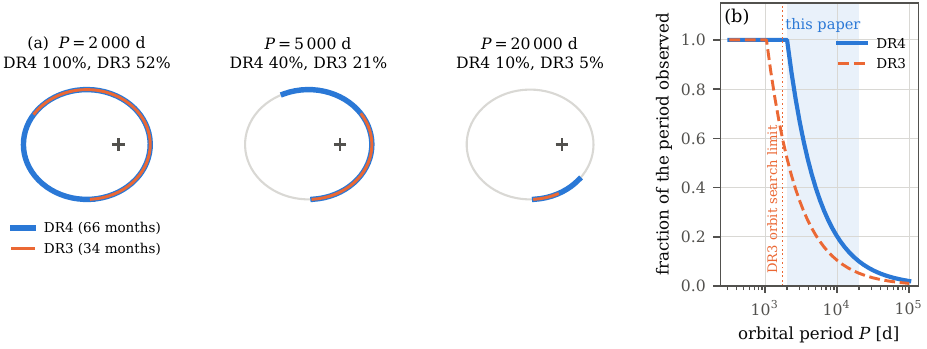}
\caption{What a partial orbit is. (a) Face-on Keplerian orbits ($e=0.5$, same starting phase) with periods of 2000,
5000 and 20\,000\,d; thick: the part observed within the 66-month DR4 baseline (25 July 2014 -- 20 January 2020),
thin: within the 34-month DR3 baseline; the percentages give the observed fraction of the period. (b) Observed
fraction of the period versus period for DR3 and DR4. Dotted: the DR3 orbit search limit (observing baseline divided
by 0.6; \citealt{Halbwachs2023}). Shaded: the regime of this paper, about 1--10 times the DR4 baseline. Orbits longer than the DR4 baseline, almost all of the shaded regime, are only partly observed even in DR4.}
\label{fig:partial}
\end{figure*}

DR4, released on 2 December 2026, covers 66 months (25 July 2014 -- 20 January 2020; the epoch astrometry examined here starts on 11 October 2014) and publishes CCD-level along-scan epoch
astrometry for all sources processed by the main astrometric solution: $1.296\times10^{11}$ rows, 62\,TB, available
only through DataLink \citep{GaiaDR4DataModel,GaiaDR4Web}. A search for partial orbits can then use the raw time
series of any source instead of catalogue summaries. Figure~\ref{fig:partial} shows how much of such an orbit DR3 and
DR4 observe.

Searches published since the release already reach this regime. \citet{ElBadry2026long} combined DR4 epoch astrometry with
archival imaging and report 12 BH binaries with periods of 4.5--26\,yr, ten of them longer than the DR4 baseline; with the
\textit{Gaia} data alone, their $3\sigma$ lower limits on the companion mass exceed $3\msun$ for six.
\citet{Mouzykantskii2026} fitted the epoch astrometry of 416\,257 stars with $G<16$, RUWE $>1.15$ and no DR4 orbital solution and report
six companions above $5.4\msun$ at 99\% confidence, one with a period longer than the data. Their search is close to mine: for each star it takes
the smallest mass function within $\dchi\le9.21$ of the best fit, at the fitted parallax plus $2\sigma$. They measure its false-alarm rate and
completeness (32\% of injected 5--15\msun{} companions, 13\% at periods of 8--12\,yr), but not the coverage of that bound; the limits they quote for the six systems, like those of \citet{ElBadry2026long}, are percentiles of posterior samples.
\citet{ElBadry2026open} fitted orbits to the epoch astrometry of the whole catalogue and list 45 BH candidates. Of the orbits that they inject into real DR4 data with $a_0$ above five times the star's epoch uncertainty, they recover 77\% at
1000--1500\,d but 5\% at 3000--4000\,d. Their 95\% posterior intervals contain the true value for 92\% of the solutions at fitted periods above 1000\,d, and the fitted
mass function is more than $5\sigma$ too high in $5\times10^{-4}$ of the accepted injections.
\citet{Tenachi2026} fitted orbits to the epoch astrometry of all 77 million stars with $G<16$, at periods up to three times the baseline, and to the epoch
velocities. They calibrate the false-alarm probability on 5.5 million data sets with shuffled epochs and report a 1.31\,d BH binary and ten further candidates. \citet{ZhouGu2026} applied the bound of the preprint of this paper, with a continuous
optimiser in place of my grids, to 239 partial arcs and found no robust lower limit above $1.4\msun$.
\citet{Scaringi2026} searched for wide companions of white dwarfs in DR4 and archival positions. They find that for arcs that do not close, the prior largely sets the companion mass, and that with \textit{Gaia} data alone a Gaussian prior on the
Thiele--Innes constants would raise their lower mass limits about sevenfold. The limit of this paper uses no such prior.

Several groups prepared for these data with summary statistics, epoch-astrometry fitting codes, spectroscopic
follow-up and population inference (Supplement~S2). Bayesian orbit codes for epoch astrometry
\citep{Baycroft2026,Hobbs2026} report posterior percentiles of the companion mass (\citealt{Hobbs2026} tests the coverage of the
credible intervals for the orbital elements with 180 injections); the limit here is instead a
frequentist lower bound with measured coverage, for use with a false-alarm rate calibrated for the whole search.
\citet{Simon2026} and \citet{ElBadry2026} show that many DR3
compact-object candidates are spurious, which motivates conservative vetting. The linear Thiele--Innes separation and
grid-based profile likelihoods are standard tools \citep{Lucy2014a,Lucy2014b,Halbwachs2023}. Orbits that are sparsely or only partly observed are usually sampled by rejection from the prior
\citep{PriceWhelan2017,Blunt2017}; for imaged companions, \citet{Pearce2015} give ranges of the orbital elements that do not depend on a prior, and \citet{FerrerChavez2021} measure biases and the coverage of credible intervals
for arcs of about 0.5\% of the period. \citet{Ranalli2018} tested $\Delta\chi^2$ and information criteria as detection thresholds for planets in simulated \textit{Gaia} data. In a literature search
up to 31 December 2026, including the DR4 papers on arXiv, I found, apart from that application of the present bound, no published method that gives a one-sided lower limit on the companion mass from
\textit{Gaia} epoch astrometry with a certified minimum over the linear orbital parameters for every orbital shape
examined, or a one-sided mass limit whose coverage of the true mass was measured by injection; the injection tests of posterior intervals cited above are the closest. The search over shapes itself is numerical and checked by brute force.

I therefore ask how
massive a dark companion the data alone require when DR4 shows part of an orbit, and how a search over the whole
catalogue can report such limits without being dominated by noise. The paper gives such a limit, using the standard Frank--Wolfe
duality-gap certificate \citep{Jaggi2013}, a conservative parallax and primary mass, and a search that stays conservative in the
long, flat valleys of partial orbits. It calibrates a detection threshold to a per-star false-alarm rate and measures how wrong
error scales, outliers and correlated noise change it. It gives a selection function for this method and period range, for
comparison with population models, and shows how few long-period companions survive a preselection on the renormalised unit weight error
(RUWE; \citealt{Lindegren2021astro}) at feasible download budgets. Finally, it reports a pre-registered application to DR4. The noise
gate stopped that search, and I describe the cause: transit-level outliers in a random control sample, about 11 times more
frequent than the error model predicts and clustered within visits. I then measure, on other random stars and on orbits injected into real DR4 residuals with randomised signs,
how many false candidates the rules let through and how often the limit fails. A separate search of the same targets with stricter rules,
archived before its fits, recovers the published Gaia~BH26 and adds no candidate.

Section~\ref{sec:model} describes the forward model, Sect.~\ref{sec:limit} the conservative lower limit,
Sect.~\ref{sec:lee} the look-elsewhere calibration and Sect.~\ref{sec:robust} the robustness to realistic noise
failures. Section~\ref{sec:bh3} tests the method on the real epoch data of Gaia~BH3, and Sect.~\ref{sec:selection}
gives the selection function and the DR4 search plan. Section~\ref{sec:dr4} reports the DR4 run, the tests that followed it and the separate search. Sections~\ref{sec:model}--\ref{sec:selection}
describe the method as it was fixed before the release; the steps after the noise gate were never reached in the archived run.

The first version, with a frozen copy of the code and the run
configuration, was deposited at Zenodo (doi:\zenodoDOI) before the \textit{Gaia} DR4 release of 2 December 2026, so
that the method, thresholds and decision rules were fixed before the data were seen; later changes are reported
as deviations from this deposit. For inputs that can only be measured on DR4 (the error-inflation value and the noise
verdict of the control sample) or chosen once the DR4 catalogue is known (the prefilter) the \emph{procedure} is fixed here, and it
depends only on the control sample and the catalogue statistics, never on the candidates' epoch data. Because the DR4
run stopped before any target was fitted (Sect.~\ref{sec:dr4}), every other DR4-dependent statement here (expected numbers, thresholds, prefilter yields)
remains a prediction from simulation under Gaussian noise and from the Gaia BH3 and pre-release tests.

\section{Forward model}\label{sec:model}
Details of the forward model, the search grids, the isochrone rule, the brute-force comparison and the timing are
given in Supplement~S3.

\subsection{Scanning law}

I simulate \textit{Gaia} transits in two independent ways. (i) A nominal scanning law built from
the spin geometry of \citet{Lindegren2012} (6\,h spin period, basic angle $106.5^\circ$, spin axis at $\xi=45^\circ$ from
the Sun, precession parameter 4.22), whose unknown initial phase I fitted to DR3. The value 4.22 rounds the 4.220745 that \citet[Sect.~5.2]{GaiaPrusti2016} give for 5.8 revolutions per year and a 63\,d precession period;
it gives a mean precession period of 62.99\,d. The law reproduces DR3 transit
counts of 3008 bright stars with $r=0.94$. (ii) Predictions of ESA's Gaia Observation Schedule Tool (GOST) on the 49\,152-pixel
HEALPix grid ($N_{\rm side}=64$) distributed with \texttt{gaiamock} \citep{ElBadry2024gaiamock};
for each star the transits of the nearest pixel centre (pixel size $0.92^\circ$) are used, so the
statistics, not individual transits, are correct. The two scanning laws agree in transit counts and scan angles. For 264
 real DR3 stars the ratio of actual to GOST transit
counts is $0.911$ ($r=0.955$), so all simulations below use GOST plus a random 9\% data loss
(DR4 control stars: 0.870; Supplement~S13).

\subsection{Measurements and noise}
Each field-of-view transit yields one along-scan (AL) abscissa per CCD; following
\citet{ElBadry2024gaiamock} I combine the 8--9 AF CCDs of a transit into one AL measurement per transit with
$\sigma_{\rm FoV}=\sigma_{\rm CCD}/\sqrt8$ (their adopted value; \textit{Gaia} has nine AF CCDs and the BH3 file averages 8.4
used CCDs per transit, 8.8 before removing flagged outliers, so $\sqrt8$ is slightly conservative), where $\sigma_{\rm CCD}(G)$ is the empirical relation of
\citet{Holl2023} (their Fig.~3, ``EDR3 adjusted''). For $G<13$ an additional scatter with standard deviation $\sigma_{\rm ex}\sim U(0,0.04)$\,mas (drawn once per
star, applied independently to each transit) is added to the data but \emph{not} to the reported uncertainty \citep{ElBadry2024gaiamock}. The
photocentre moves as
$\Delta\alpha^*=BX+GY$, $\Delta\delta=AX+FY$ with $X=\cos E-e$, $Y=\sqrt{1-e^2}\sin E$
\citep{Halbwachs2023}, on top of the five-parameter single-star motion, and the AL measurement is
$w=\Delta\alpha^*\sin\psi+\Delta\delta\cos\psi$.

The noise model reproduces the RUWE of 600 DR3 orbital binaries from their published orbits.

\section{Profile likelihood and a certified lower limit}\label{sec:limit}

\begin{figure*}
\centering
\includegraphics[width=\textwidth]{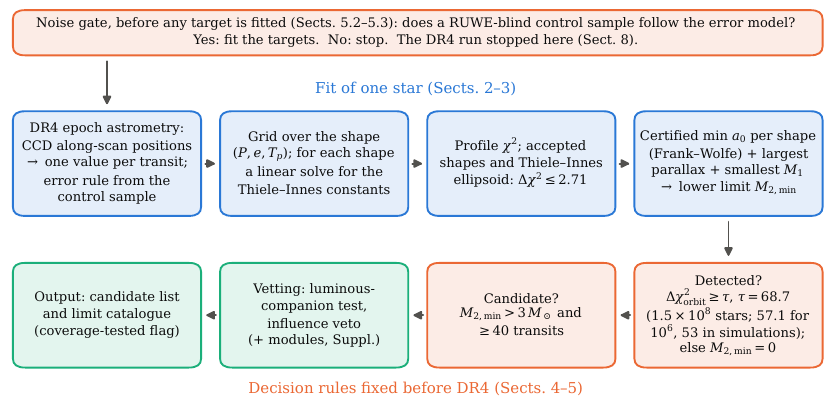}
\caption{The method as a pipeline. The fit (top row; Sects.~\ref{sec:model} and \ref{sec:limit}) returns for every
star the detection statistic $\dchi$ and the lower limit $\mtwomin$; the decision rules (bottom row;
Sects.~\ref{sec:lee} and \ref{sec:robust}) are fixed before DR4. The thresholds shown are those of the DR4 run
(Sect.~\ref{sec:lee}); the noise gate at the top stopped that run before any target was fitted (Sects.~\ref{sec:robust} and \ref{sec:dr4}).
The archived rules do not exclude stars with another source within $2''$, for which the limit can fail (Sect.~\ref{sec:dr4}).}

\label{fig:flow}
\end{figure*}

Figure~\ref{fig:flow} summarises the method. This section describes the fit and the lower limit, and
Sects.~\ref{sec:lee} and \ref{sec:robust} describe the decision rules that turn limits into candidates. Algorithm~1
lists the steps for one star in the order of the DR4 code.

\begin{figure*}[t!]
\noindent\fbox{\parbox{\dimexpr\linewidth-2\fboxsep-2\fboxrule\relax}{\small
\textbf{Algorithm 1.} Lower limit and decision for one star in the DR4 run, in the order of the code
(symbols in Supplement~S1).\par\smallskip
\textit{Input:} the along-scan abscissae $w_i$ with uncertainties, the scan angles $\psi_i$ and times; from the catalogue $G$, $G_{\rm BP}-G_{\rm RP}$ and the parallax with its uncertainty, which enter only $M_{1,\rm low}$.\par
\textit{Output:} $\dchi$, $\mtwomin$, a candidate flag and the outcome of each check.\par\smallskip
\begin{enumerate}\setlength{\itemsep}{0pt}\setlength{\topsep}{2pt}
\item Apply the DR4 error rule of the star's magnitude slice and clip outliers within visits (Sect.~\ref{sec:robust}).
\item Cheap stage: compute $\dchi$ on a coarse sub-grid; stars below $\tau_1$ stop here (Supplement~S8).
\item Fit the single-star (five-parameter) model; its $\chi^2$ is the reference for $\dchi$.
\item Search the shapes $(P,e,T_p)$ on the zooming grids of Sect.~\ref{sec:limit}. For each shape solve the linear
weighted least-squares step for $\boldsymbol{x}=(A,B,F,G)$ and the astrometric parameters, which gives
$\chi^2(P,e,T_p)$, $\hat{\boldsymbol{x}}$ and $\mathsf{C}$. Keep the smallest value, $\chi^2_{\rm min}$;
$\dchi$ is the improvement over the single-star fit.
\item Per-star error scale: if $\chi^2_{\rm min}/(N-12)>1$, multiply the uncertainties by its square root and repeat
steps 3--4 (Sect.~\ref{sec:robust}); the decision uses the scaled $\dchi$, the unscaled value is stored, and a
star that only the scale pushes below $\tau$ is listed for review.
\item Accept every shape with $\chi^2\le\chi^2_{\rm min}+\Delta$ ($\Delta=2.71$); set $b=\chi^2_{\rm min}+\Delta-\chi^2(P,e,T_p)$.
\item For each accepted shape: compute the certified lower bound of $a_0$ over the ellipsoid $\mathcal{E}$
(Frank--Wolfe dual bound, Sect.~\ref{sec:cert}); take $\varpi_{\rm hi}=\hat\varpi+\sqrt{b\sigma_\varpi^2}+\delta\varpi_{\rm ZP}$,
with $\hat\varpi$ and $\sigma_\varpi$ from the joint fit of that shape and a zero-point allowance $\delta\varpi_{\rm ZP}=0.05$\,mas (Supplement~S13);
convert $f=(a_0/\varpi_{\rm hi})^3/(P/{\rm yr})^2$ to $M_2$ with the isochrone lower limit $M_{1,\rm low}$.
\item $\mtwomin$ is the minimum of this bound over all accepted shapes (never a mixture of bounds from different shapes).
\item Candidate if $\dchi\ge\tau$, $\mtwomin>3\msun$ and at least 40 transits.
\item For candidates only: refit with the other error form and, if the best period is 100--500\,d, with a 10\,d period
floor; the reported limit is the smallest of the two or three (Supplement~S8 and S13). A star
not detected ($\dchi<\tau$) with the other error form, or whose reported limit is $\le3\msun$, is not a candidate and is listed separately. A
non-positive best-fit parallax sends the star to a review table (\texttt{plx\_nonpos}). Then the influence veto, the
luminous-companion and dust tests and the test for systematics shared with neighbouring stars (Sects.~\ref{sec:outliers}, \ref{sec:vetting} and
Supplement~S14).
\end{enumerate}}}
\end{figure*}

\subsection{Linear--nonlinear separation}
For a fixed orbital shape $(P,e,T_p)$ the model is linear in the five astrometric parameters and
the four Thiele--Innes constants $\boldsymbol{x}=(A,B,F,G)$. Every shape is therefore solved by a
weighted least-squares step, yielding $\chi^2(P,e,T_p)$, the best $\boldsymbol{x}$, its precision
matrix marginalised over the astrometric parameters, and the parallax. This separation is standard
\citep{Lucy2014a,Halbwachs2023}. For partial orbits the difficulty lies in the search over the nonlinear
shapes. The search domain is $100\le P\le10^5$\,d and $0\le e\le0.95$.

The search proceeds on zooming grids rather than with local optimisers, which can stall in the
long, flat valleys typical of partial orbits: (a) a coarse grid uniform in frequency below the
baseline and in $\log P$ above it; (b) at every grid period, $7\times7$ zooms in $(e,{\rm phase})$,
which gives the profile $\chi^2(P)$, restarted from the solutions of neighbouring periods to
follow the valley; (c) three-dimensional zooms around the best solutions; (d) at every period, a
zoom towards the accepted shape that minimises the \emph{mass limit} rather than $\chi^2$; (e) two
rounds of period refinement around the periods with the smallest limits. Kepler's equation is
solved with five Halley iterations. The code is written in JAX \citep{jax2018}, vectorised over
stars, in double precision, and was run on CPU only. A small ridge, $10^{-8}$\,mas$^{-2}$, keeps the linear solve defined at the longest
periods, where the orbit becomes degenerate with the proper motion; the certificate of Sect.~\ref{sec:cert} holds for
this ridge-modified region. Smaller ridges ($10^{-10}$, $10^{-12}$) change no candidate status in a test on 300
long-period trials (26 candidates in each case), and 299 and 298 of the 300 limits change by less than 1\%.

\subsection{Acceptance region}
A shape is accepted if $\chi^2\le\chi^2_{\rm min}+\Delta$, with $\Delta=2.71$ (one-sided 95\% for one
parameter under Wilks' theorem; \citealt{Wilks1938}). The lower limit is the minimum companion
mass over all accepted shapes and all $\boldsymbol{x}$ inside the accepted Thiele--Innes ellipsoid
$\mathcal{E}=\{\boldsymbol{x}:(\boldsymbol{x}-\hat{\boldsymbol{x}})^{\rm T}\mathsf{C}^{-1}(\boldsymbol{x}-\hat{\boldsymbol{x}})\le b\}$,
$b=\chi^2_{\rm min}+\Delta-\chi^2(P,e,T_p)$, where $\mathsf{C}$ is the covariance of the Thiele--Innes vector
$\boldsymbol{x}$ marginalised over the five astrometric parameters, so $\mathcal{E}$ is the projection of the joint
confidence region onto $\boldsymbol{x}$. Because Wilks' theorem is only asymptotic for the
nonlinear parameters, the actual coverage is measured by injection (Sect.~\ref{sec:coverage}), as
\citet{Lucy2014b} did for orbit confidence intervals. The injections use random orientations and sky positions, so
near-face-on orbits and varied scan geometries are included. The trials of the selection function
(Sect.~\ref{sec:expected}) extend to $e=0.95$; with the DR4 primary-mass rule the 95\% limit exceeds the true mass in
0.69\% of the detected trials at $e=0.8$--0.95 and in 1.08--1.20\% in the three lower eccentricity strata.

For a scalar such as $M_2$ the $\chi^2_1$ calibration holds however many nuisance parameters are profiled. The period,
however, is often multi-modal and weakly constrained, so the regularity conditions of Wilks' theorem may fail and a
wider region could be argued for. I refitted 1000 randomly chosen detected trials of the selection function with
$\Delta=4.61$ and 6.25 (the values for two and three parameters). The exceedance falls from 1.10\% to 0.30\% and
0.20\%, but the median limit falls by 7.6\% and 12.4\%, and 6.8\% and 10.2\% of the candidates are lost. Because the exceedance at $\Delta=2.71$ is already well below the
nominal 5\%, I keep $\Delta=2.71$.

\subsection{A certified minimum of \texorpdfstring{$a_0$}{a0}}\label{sec:cert}
With $\boldsymbol{y}_u=(A+G,\,B-F)$ and $\boldsymbol{y}_v=(A-G,\,B+F)$ the photocentre semi-major
axis is
\begin{equation}
a_0=\tfrac12\left(|\boldsymbol{y}_u|+|\boldsymbol{y}_v|\right),
\end{equation}
a norm of $\boldsymbol{x}$. For every $\boldsymbol{z}=(\boldsymbol{p},\boldsymbol{q})$ with
$|\boldsymbol{p}|,|\boldsymbol{q}|\le\frac12$, the Cauchy--Schwarz inequality gives
$\boldsymbol{z}^{\rm T}\boldsymbol{y}\le a_0$, hence
\begin{equation}
\min_{\mathcal{E}}a_0\;\ge\;\boldsymbol{z}^{\rm T}\hat{\boldsymbol{y}}-\sqrt{b}\,\sqrt{\boldsymbol{z}^{\rm T}\mathsf{C}_y\boldsymbol{z}},
\end{equation}
where $\mathsf{C}_y$ is the covariance in $\boldsymbol{y}$ space. I maximise the right-hand side
over $\boldsymbol{z}$ with Frank--Wolfe iterations \citep{FrankWolfe1956} using exact line searches.
\emph{Every iterate is a valid lower bound}: the inequality holds for any feasible $\boldsymbol{z}$, and iterates are
rescaled to $|\boldsymbol{p}|,|\boldsymbol{q}|\le\frac12$ before the bound is evaluated, so the reported value is always
this dual bound. The maximum of the bound over $\boldsymbol{z}$ equals the true minimum under two conditions: $a_0$ is
a norm of $\boldsymbol{y}$ whose dual unit ball is the compact, convex set of feasible $\boldsymbol{z}$, and the
accepted region is a compact, convex ellipsoid ($\mathsf{C}_y$ positive definite, which holds whenever the linear
solve is well posed). The proof is a separating-hyperplane argument (Supplement~S15): if the minimum $m$ of $a_0$ over
the ellipsoid is positive, the convex set $\{a_0<m\}$ and the ellipsoid are disjoint, and the normal of a hyperplane
separating them, scaled into the dual ball, gives a bound equal to $m$. The argument needs neither differentiability
of $a_0$ (face-on orbits) nor a well-conditioned $\mathsf{C}_y$; conditioning affects only how fast the iteration
converges.

The bound is evaluated in double precision without directed rounding, so it is certified up to rounding, at most $5\times10^{-7}$ of $a_0$ in tests with extreme conditioning (Supplement~S15).
The iteration count is fixed rather than set by a gap tolerance. An unconverged iterate can only make the limit looser,
and the cheaper one-step bound used for some shapes never exceeds the full one. Taking the minimum of a valid bound
for each accepted shape therefore gives a valid lower bound over all shapes examined; shapes that the search does not visit are not
covered (Sect.~\ref{sec:bruteforce}). On the real and simulated
stars of this paper the remaining gap is negligible; it becomes large only for synthetic ellipsoids with eigenvalues
spread over many decades. The duality gap, face-on orbits and the number of shapes that receive the full bound are
discussed in Supplement~S15.

\subsection{From \texorpdfstring{$a_0$}{a0} to \texorpdfstring{$M_2$}{M2}}
For a dark companion
\begin{equation}
f\equiv\frac{(a_0/\varpi)^3}{(P/{\rm yr})^2}=\frac{M_2^3}{(M_1+M_2)^2}.
\end{equation}
Both nuisance quantities are treated conservatively. The parallax is the \emph{largest} value
inside the same confidence region, $\varpi_{\rm hi}=\hat\varpi+\sqrt{b\,\sigma^2_\varpi}$, because a
larger parallax implies a smaller physical orbit (in the DR4 run a zero-point allowance of 0.05\,mas is added to
$\varpi_{\rm hi}$);
 $\sigma^2_\varpi$ is the marginal variance of the parallax in the joint fit,
including its covariance with the Thiele--Innes constants. Both $\min_{\mathcal{E}}a_0$ and $\varpi_{\rm hi}$ are
computed for each accepted shape with that shape's own $b$, the mass limit is evaluated shape by shape, and only then
is the minimum over shapes taken, so no bound from one shape is combined with a bound from another. For a
non-positive $\varpi_{\rm hi}$ no physical orbit is accepted and no limit exists; the code sets $10^{-3}$\,mas, which gives an enormous mass limit, and the release-day
pipeline therefore moves stars with a non-positive best-fitting parallax to a review table (flag \texttt{plx\_nonpos}). The simulations count such
stars as candidates and, where it applies, as failures: 6 of the 10\,012 candidates with a stored parallax have one, all at $G=18.4$, and 5 of the 6 limits exceed the true mass.
A parallax that is biased low by more than the allowance makes the limit too high (Sect.~\ref{sec:discussion}).

Since $M_2$ increases with $M_1$ at fixed $f$,
the primary enters through a conservative lower limit $M_{1,\rm low}$. I take all points of the
MESA Isochrones and Stellar Tracks (MIST) v1.2 \citep{Dotter2016,Choi2016} (\textit{Gaia} EDR3 passbands,
$-4\le[{\rm Fe/H}]\le0.5$, ages 0.1--14\,Gyr, current masses so that red-giant mass loss is
included) whose $(M_G,\,G_{\rm BP}-G_{\rm RP})$ is consistent with the observed magnitude and colour
for some parallax within $\hat\varpi\pm2\sigma_\varpi$ (in the DR4 run the catalogue parallax with its uncertainty
inflated for RUWE as prescribed by \citealt{ElBadry2025}, Supplement~S2) and some extinction $0\le A_G\le A_{G,\rm up}$
(Sect.~\ref{sec:vetting}); extinction moves the star along the reddening vector of
\citet{Babusiaux2018}, and tolerances of 0.10\,mag in $M_G$ and 0.04\,mag in colour absorb grid
spacing and model systematics. $M_{1,\rm low}$ and $M_{1,\rm up}$ are the smallest and largest
consistent masses, widened by 5\%, about the half-range of the PARSEC and BaSTI masses of Gaia~BH3
(\citealt{Panuzzo2024}, Appendix~D); they are passed to the fit as $M_1=M_{1,\rm low}e^{2\sigma}$ with
$\sigma=\ln(M_{1,\rm up}/M_{1,\rm low})/4$ rounded up to a multiple of 0.05 (at least 0.05), so that
$M_1e^{-2\sigma}$ is exactly $M_{1,\rm low}$ and $M_1e^{2\sigma}\ge M_{1,\rm up}$. For Gaia~BH1, BH2 and BH3 this gives 0.67--1.26,
0.73--2.65 and 0.72--2.14\msun, bracketing the published 0.93, 1.07 and 0.76\msun\
\citep{ElBadry2023BH1,ElBadry2023BH2,Panuzzo2024}; a metallicity floor of $-1$ would have put the
limit for the metal-poor BH3 above its published mass.

The limit assumes single-star evolution. A stripped or mass-losing giant could be lighter \citep{Nagarajan2026}. Per-star
masses from \textit{Gaia} XP spectra, which could also flag pre-main-sequence or evolved primaries, are not used, and
the 5\% widening covers only isochrone-model systematics, so a candidate stays provisional until spectroscopy gives
its primary mass. The selection function (Sect.~\ref{sec:selection}) was computed with the more conservative $e^{-2\sigma}$ rule
($M_{1,\rm low}=M_1e^{-2\sigma_{\ln M_1}}$), and so were the Gaia~BH3 limits of Sect.~\ref{sec:bh3} ($M_1=0.76\msun$,
$\sigma_{\ln M_1}=0.25$, i.e.\ $M_{1,\rm low}\approx0.61M_1$). The function $f_{\rm min}$ itself is independent of the
$M_1$ assumption and is passed to the luminous-companion test (Sect.~\ref{sec:vetting}).

A star is a candidate if (i) $\dchi\ge\tau$ ($\tau=53$ in all simulations of this paper; in the DR4 run $\tau$
depends on the number of stars searched, Sect.~\ref{sec:lee}), (ii) $\mtwomin>3\msun$ and
(iii) it has at least 40 transits. The coverage of vetted candidates is given only for $G<17$
(Sect.~\ref{sec:coverage}); the DR4 run searches $10\le G<17$ by default (Sect.~\ref{sec:robust}), and its limit
catalogue marks a limit as coverage-tested only for $10\le G<17$, $\dchi\ge200$ (the range of all vetted trials,
Sect.~\ref{sec:lee}) and no short-period flag (Supplement~S13).

\subsection{Validation by brute force}\label{sec:bruteforce}
Independently of the zooming strategy, a brute-force search evaluates at every period the full
grid $e\in[0,0.95]\times360$ phases (34\,560 shapes per period) with the same certified $a_0$
bound. For eight test systems (true $M_2=10$ and $0.6\msun$, $P=1000$--7368\,d) the fast limit is
never above the brute-force limit and at most 1.0\% below it (e.g.\ $8.844$ vs $8.893\msun$ for
$10\msun$ at 1000\,d). Inside the accepted valley the fast profile also matches the brute-force profile.

That comparison searched only the periods of the accepted valley. Two further ones cover all periods from 100 to $10^5$\,d for
simulated systems ($M_2=4$--$20\msun$, $P=2000$--20\,000\,d) whose fast limit lies between 2 and $4.5\msun$, near the decision boundary.
The first has 24 detected systems. In 23 of them the fast limit is
at most 1.2\% below the brute-force limit. In one it is 2.1\% \emph{above} it ($2.509$ against $2.458\msun$), a rate of 4\% with a 95\%
interval of 0.1--21\%. In this system the best-fitting shape at the critical period has $e=0.95$, while the
accepted shape with the smallest mass has $e=0.47$; the zoom starts from the first and does not reach the second. The
certificate therefore holds for each shape examined, but the search can miss the best shape. \citet{ZhouGu2026} raise the same
concern about coarse phase grids.

Because that system was a fairly weak detection ($\dchi=877$), the second comparison takes 40 new systems with $53\le\dchi<1000$; its
criteria were written down before it was run. No fast limit is above the brute-force limit by more than 0.1\% (95\% upper limit 8.8\%
of systems). In 37 the fast limit is at most 0.3\% below it, and in three it is 5, 7 and 39\% below. In these three more shapes are
accepted than the 8192 that receive the full Frank--Wolfe bound. With the full bound applied to every accepted shape
the fast and brute-force limits agree to 0.1\%, so the fast limit was valid but loose. In neither comparison does a limit
move across $3\msun$. The two methods share the code that evaluates one shape, which is tested separately (Supplement~S6). The coverage tests of
Sect.~\ref{sec:coverage} use the same search and include such errors, but a candidate with a limit close to $3\msun$ should be checked by brute force.

Both of these comparisons chose their systems by the fast limit itself (2--4.5\msun), so an error that puts a limit far too high could not have entered them. A third one, with criteria written down before it was run, therefore takes the
first 30 candidates ($\dchi\ge53$, fast limit above $3\msun$, no upper bound) among systems drawn as for the second one. No fast limit is above the brute-force limit by more than 0.1\% (95\% upper limit 11.6\% of systems), and none crosses $3\msun$.
In 29 the fast limit is at most 2.5\% below it. In one it is 12\% below, again because more shapes are accepted (45\,118) than receive the full bound; with the full bound the two agree.

A fourth one takes the hardest cases among the stored trials of the selection function (Sect.~\ref{sec:expected}), regenerated from their seeds; its samples and criteria were fixed before it was run.
Of the 641 candidates (MIST rule of Sect.~\ref{sec:limit}) whose best fit lies at the edge of the eccentricity grid ($e\ge0.94$), 40 were drawn at random. In 3 of them the fast limit is above the brute-force limit, by 0.3, 0.4 and 3.9\%
(7.5\% of systems; 95\% interval 1.6--20.4\%); none crosses $3\msun$. For 18 of the 40, mostly very strong signals, fewer than 1000 shapes of the fixed brute-force grid were accepted, or none, and I refined that grid until at
least 1000 shapes were accepted; this step was added during the run. The brute-force limit is itself a minimum over a finite grid and can only be too high: in two of these 18 systems, where every accepted shape received the full bound, the fast limit is 0.9 and 1.8\% lower. A search error below about 2\% could therefore go unnoticed in such systems. The second sample is all 38 candidates with $\dchi<1000$ whose limit exceeds the true mass. With brute force all 38 still exceed it, and only one limit is too high, by 0.3\%.
In the other direction the fast limit is up to 3.7\% below the brute-force limit in the first sample and up to 9.3\% in the second, which is conservative.
The failures of weak candidates therefore come from the noise and the acceptance region, not from the search. Six of these 38 limits are above $100\msun$, all at $G>17$ and three of them with a negative fitted parallax, so a very large limit from a weak signal is a warning, not a discovery.

A last check refitted 200 random candidates of the selection function one star at a time; the stored fits had run in batches of four. The two runs should agree, but in four systems, all with a true $e<0.1$, the limit rose by 0.4--2.3\%: rounding differences had sent
the numerical search to another set of shapes. Brute force supports the stored value in three of the four. In the fourth the stored limit is itself 5.8\% too high ($12.36$ against $11.69\msun$; 7.6\% in the refit). I then checked by brute force all 20 of the 200 whose best fit has $e<0.1$, with
criteria fixed before the run: two stored limits are too high, by 2.1 and 3.1\% (10\% of systems; 95\% interval 1.2--31.7\%), and none crosses $3\msun$.

Where the fast limit is too high, the excess is at most 5.8\% in the systems tested, but it is not bounded by a proof: a candidate whose limit is within about 10\% of $3\msun$, or whose best fit has $e\ge0.94$ or $e<0.1$, should be checked by brute force. Brute force removes only the search error; on DR4 such fits need the stricter treatment of Sect.~\ref{sec:dr4}.

A search that explores only the neighbourhood of the best solution is \emph{optimistic}: for 30 simulated
$10\msun$ systems its limit was higher in all 30 cases (median 9\%, worst 55\%). The reason is
shown in Fig.~\ref{fig:bh3}c: in a partial orbit the accepted region is a long valley in $P$,
and $\mtwomin$ is reached at its short-period end, because the same curvature of the arc is
produced by a smaller orbit with a shorter period. In the example used for illustration the local search gave $4.59$, the full search $2.96$ and brute force $2.97\msun$. A limit that is
too high can turn an ordinary star into a BH candidate.

A full fit takes 0.63--0.93\,s per star (40--100 transits) on a 12-thread desktop CPU.

\subsection{Code development and use of generative AI}\label{sec:ai}
Most of the code was written with generative-AI
assistance (Anthropic's Claude, used through Claude Code; versions in the Acknowledgments). The assistant wrote and
debugged analysis code, ran the simulations, searched the literature, and drafted and edited text. I set the goals, the scope and what the paper reports;
many of the choices of method and tests were proposed by the assistant, and I had the final say. Its output was
checked with unit tests, with the brute-force comparison above, and with a script that compares the main numbers of the
paper with the logs of the runs that produced them. Material that is not mine gave four further checks: the \texttt{gaiamock} fit of
Gaia~BH3 (Supplement~S6), a mock catalogue made by another team (Sect.~\ref{sec:robust}), the DR4 catalogue parallaxes (Supplement~S16), and the DPAC
black-hole masses (Sect.~\ref{sec:dr4}). No data or results were generated by the language model itself.

\section{Look-elsewhere calibration}\label{sec:lee}

\subsection{The failure}
The $\Delta\chi^2=2.71$ interval assumes that an orbit exists and that the true shape is near the
best fit. For a star without a companion the grid search tries thousands of shapes, and one of
them lowers $\chi^2$ by $\sim15$ by chance. The single-star model ($M_2=0$) is then ``excluded''
and the lower limit becomes positive. Because $f\propto(a_0/\varpi)^3/P^2$, a noise-level $a_0$
combined with a short spurious period and a small parallax corresponds to a very large mass. In
a selection-function run without a look-elsewhere threshold (Sect.~\ref{sec:coverage}) no false candidate appeared up to
2\,kpc ($G\le16.2$), but at 4\,kpc ($G=17.65$) 28 of 288 non-BH systems became ``candidates''.
These were all 28 false candidates among 1440 non-BH systems in that run, and the threshold derived below removes every one of them.
For pure-noise $1\msun$ dwarfs the false-candidate fraction is 21\% at $G=17$--18 and 38\% at
$G=18$--19 (Fig.~\ref{fig:threshold}b); almost all spurious solutions have best periods of
100--700\,d. The look-elsewhere effect is well known in general \citep{GrossVitells2010}, and
analytical false-alarm probabilities exist for linear periodograms of \textit{Gaia} astrometry
\citep{DelisleSegransan2022}; for the full Keplerian grid search over partial orbits used here I
calibrate the threshold by simulation.

\subsection{Pure-noise distribution and tail model}
Tail-model variants, the Euler-characteristic cross-check, a test of the leverage correction used below and the
comparison with \citet{LammersWinn2026} are given in Supplement~S4.

\begin{figure*}
\centering
\includegraphics[width=\textwidth]{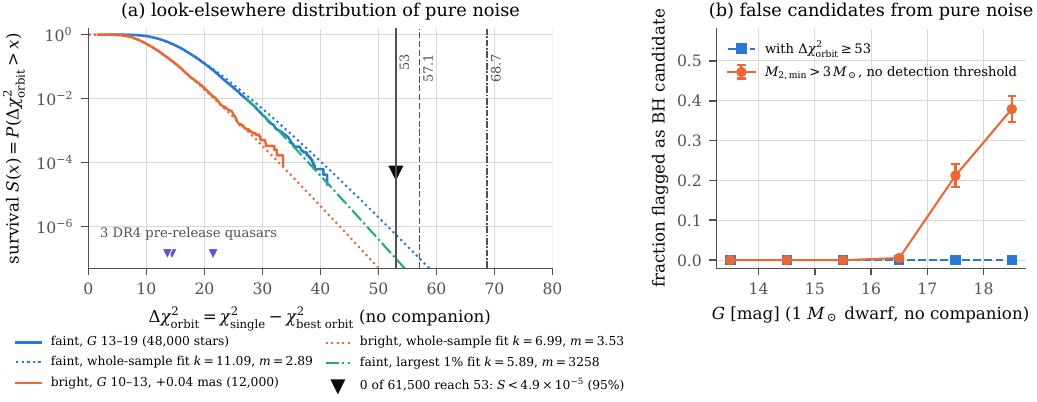}
\caption{Look-elsewhere calibration. (a) Survival function of $\dchi$ for 60\,000 stars without companions
(steps), the whole-sample fits of the tail model $S(x)=1-F_k(x)^m$ (dotted; the
faint-star fit sets the DR4 rule) and, for the faint stars, the fit to the largest 1\% (dash-dotted, conditional on $x\ge27.1$).
The filled triangle is the measured 95\% upper limit at $\dchi=53$ (0 of 61\,500 stars: this run and a separate 1500-star run).
Vertical lines: 53 (selection function) and the DR4 thresholds 57.1 ($10^6$ stars) and 68.7 ($1.5\times10^8$).
Small triangles: the three quasars of the DR4-format pre-release (plotted at arbitrary height). (b) Fraction of
companion-free $1\msun$ dwarfs that would be reported as BH candidates ($\mtwomin>3\msun$, $N_{\rm tr}\ge40$)
without (circles) and with (squares) the detection threshold, in 1-mag bins of the 1200-star faint
sample (binomial errors).}
\label{fig:threshold}
\end{figure*}

I therefore require the orbit to be \emph{detected}, $\dchi\equiv\chi^2_{\rm single}-\chi^2_{\rm best}\ge\tau$,
before a positive lower limit is reported; otherwise $\mtwomin=0$. A reported limit is never below $0.05\msun$, the lower edge of the mass range of the code, and a detected orbit with a smaller bound gets the floor value; only limits above $3\msun$ enter candidate selection and coverage, so the floor does not affect them. To calibrate $\tau$ I simulated stars without companions, with 41--231 GOST transits per star:
1200 faint ones with $G\sim U(13,19)$ and reported errors, and 300 bright ones with $G\sim U(10,13)$ and errors inflated by
0.04\,mas, the default rule at $G<13$. On DR4 the control-sample rule of Sect.~\ref{sec:robust} replaces this inflation;
its additive value $a_{\rm up}$ is 0.042--0.044\,mas in simulation. The distributions (Fig.~\ref{fig:threshold}a) have median / 99th percentile /
maximum of $14.6/28.3/33.2$ for the faint and $10.3/23.3/27.1$ for the bright stars. They do not depend on $G$,
with medians of 14.2--14.9 in 1-mag slices, and only weakly on transit number, 13.6 vs 15.3 for the
lower and upper halves; fitted separately in transit-number terciles, the tail model gives
almost the same thresholds.

I model the survival function as the maximum of $m$ independent $\chi^2_k$ variables,
\begin{equation}
S(x)=1-F_k(x)^m,
\end{equation}
fitted by maximum likelihood, a simple relative of trial-factor corrections
\citep{GrossVitells2010}. On the simulations it gives $k=11.4$, $m=2.7$ for the faint and $k=7.3$, $m=3.3$
for the bright stars; the naive picture of independent $\chi^2_4$ trials, with best $m=60$, is rejected by
$\Delta\ln L=342$, because neighbouring shapes are strongly correlated and the three nonlinear
parameters add effective degrees of freedom. $k$ and $m$ should therefore be read as a flexible
tail shape, not physically. The thresholds for per-star false-detection probabilities
$\alpha=10^{-3},10^{-4},10^{-6}$ are $34.6,40.6,52.1$ for the faint and $27.8,33.3,43.9$ for the bright stars. Holding
$k$ fixed over its likelihood-allowed range ($\Delta\ln L\ge-1.92$) moves the $10^{-6}$ threshold
within 51.2--52.9 for the faint and 42.3--45.6 for the bright stars, and fits to the upper 50\% and 20\% of the faint
sample (likelihood conditional on the upper part, normalised to its observed fraction) give 51.9 and 50.1. I adopt
\begin{equation}
\tau=53,
\end{equation}
the faint-star value rounded up and above every variant ($\le52.9$), corresponding to about one false detection per $10^6$ single
stars searched. None of 61\,500 companion-free stars reaches 53, so the false-detection probability is below
$4.9\times10^{-5}$ at 95\% confidence (rule of three; $6.1\times10^{-5}$ for the faint stars alone). The $10^{-6}$ value
remains an extrapolation by a factor 40--100 beyond the directly measured $4\times10^{-5}$--$10^{-4}$ regime. In a direct run of 60\,000 further
companion-free stars, 146 of the 48\,000 faint ones reach $\dchi=30$, where the model fitted to the first 1200 predicts 257 and the fit to all 60\,000, which sets the DR4 rule, 231. The model is fitted mainly to the body and overestimates the measured
tail at this level. That alone does not show that it is conservative at 53--69; the fits to the tail only and the Euler-characteristic estimate below, which give similar or lower thresholds, support it for Gaussian noise. Other tail families give similar or lower thresholds (Supplement~S4), but all
are fitted to the same null samples, so their agreement does not confirm the $10^{-6}$ level.

For a full $G<17$ search of $1.5\times10^8$ stars, $\tau=53$ is too low: the tail model fitted to the
60\,000-star run predicts $\sim85$ false detections before the mass cut and $\sim25$ after it ($\sim100$ and
$\sim30$ with the 1500-star fit; the Euler-characteristic estimate gives
 $\sim30$ and $\sim10$). I therefore make the threshold depend on the
number of stars searched, $n_{\rm false}=N\,f_{M_2}\,S(\tau)\le0.1$, where $f_{M_2}$ is the fraction of
noise detections that pass $\mtwomin>3\msun$ and have at least 40 transits. In the faint noise stars it rises with $\Delta\chi^2$ (0.11 above 10, 0.27
above 30 with a 95\% upper limit of 0.35; the cross-checks use 0.3) and cannot be measured near $\tau$, so I adopt the
conservative $f_{M_2}=1$: every noise detection is assumed to pass the mass cut. With the 60\,000-star fit of the faint stars ($k=11.09$, $m=2.89$) this gives $\tau=57.1$ for $10^6$
stars and $\tau=68.7$ for $1.5\times10^8$.

The last value extrapolates by a larger factor, $\sim7\times10^4$ beyond the measured level, and depends on the tail model: at $1.5\times10^8$ faint stars
the bootstrap 95\% upper ends of the peaks-over-threshold fits reach
 112.4 even with
$f_{M_2}=0.3$ (the value for the fit to the highest 0.5\% of the stars, with its sampling error; the value of 75 in Supplement~S4 only changes the tail shape). Since every vetted $G<17$ trial of the selection function has
$\dchi\ge200$, the DR4 run keeps $\tau$ but flags candidates with $\dchi<112.4$ as threshold-sensitive.
An independent estimate from the expected Euler characteristic of the $\chi^2$ random field lies 2--4 units
below the tail model at the same per-star target, so I adopt the tail-model rule, the more conservative of
the two.

A prefilter, however, selects its targets with statistics (RUWE, astrometric excess noise [AEN], proper-motion mismatch) that the same noise
raises, so the null distribution of the selected stars need not follow the unconditional $S$. I therefore count a prefiltered search as a search of its parent catalogue.

\paragraph{Threshold adopted for DR4.} The DR4 run (Sect.~\ref{sec:dr4}) was to use this
rule with the 60\,000-star fit, $f_{M_2}=1$, $n_{\rm false}\le0.1$ and $N$ equal to the larger
of the number of target stars actually searched and the size of the $G<17$ parent catalogue ($1.5\times10^8$, below the DR3 count; doubling it raises $\tau$ by 1.6),
solved without rounding and never below 53. A prefiltered DR4 run therefore uses the $\tau=68.7$ of a complete one; a smaller $N$ (53 up to
$N\approx1.8\times10^5$) is accepted, with a logged warning, only for a target list that was not selected by a noise
statistic. The sign-flip null below is mandatory in
this run, and the larger of the two thresholds is used. A manually set threshold can only raise $\tau$.
The selection function and all expected numbers in this paper are computed at $\tau=53$; recounting the
20\,480 stored trials at the DR4 thresholds leaves them unchanged (9349 vetted candidates at $\tau=53$, 9348 at
$\tau=57.1$, 66 and 68.7), because all vetted $G<17$ trials have $\dchi\ge200$.

\paragraph{Empirical null from real control stars.}
The simulated null assumes Gaussian noise at the reported errors. As a data-driven alternative I fit the
single-star model to a control star, multiply the residuals of each visit by a common random sign, add the
model back and refit the orbit search. This is a wild cluster bootstrap \citep{Cameron2008,MacKinnonWebb2017}:
it keeps each transit's residual size, outliers and within-visit correlation, and destroys any coherent
orbit. Because residuals of a fitted model are shrunk by the leverage, visit blocks are rescaled by
$(I-H_{vv})^{-1/2}$ \citep{BellMcCaffrey2002}; without it $\Delta\chi^2$ is biased low by a fraction
of order $5/V$ ($V$ visits). $H$ is the hat matrix of the error-weighted five-parameter fit, computed on residuals
divided by their reported errors, so heteroskedastic errors enter through the weights.
Because the DR4 rule takes the larger of the simulated and the sign-flip
thresholds, a residual low bias of the sign-flip null cannot lower the threshold. The null rests on four
conditions: residuals symmetric in sign within a visit, independent visits, residuals close to the errors after the
leverage correction, and control stars whose noise resembles that of the targets. The last can fail for targets chosen
by RUWE or AEN, whose noise tail may be heavier than that of the RUWE-blind controls; among the DR4 control stars, those in the top
RUWE decile have 2.9 times the transit-outlier rate of the others (Supplement~S16). The power of the test is also
limited. The copies of one star share its residual sizes, so the effective sample is closer to the number of control
stars than to the number of copies, and the test checks the threshold only at the level the control sample resolves.
It also cannot reproduce noise correlated between visits or errors that repeat at the same scan angle, because the signs of different visits are independent; the former the diagnostic of Sect.~\ref{sec:diagnostic} must
catch. At catalogue scale its threshold is as model-dependent as the simulated one. In the DR4 run this null is mandatory; dry runs may use the simulated null alone.

\subsection{Coverage and false alarms in a selection function}\label{sec:coverage}
I injected $1\msun$ main-sequence primaries at random sky positions and orientations with
$e\sim U(0,0.8)$ on a grid of 6 periods (1000--10\,000\,d), 7 companions (dark 1.4, 3, 5, 10, 20\msun;
luminous main-sequence 0.5 and 1\msun) and 5 distances (0.25--4\,kpc, $G=11.6$--17.7), 16 trials per
cell, 3360 fits (methods and further detail in Supplement~S12). With the threshold:

\begin{itemize}
\item \textbf{Coverage.} Among detected orbits, the 95\% lower limit exceeds the true $M_2$ in
13/2479 detected orbits (0.5\%; 2133 dark companions and 346 luminous ones, none of the latter exceeding); per period at most 6/418 (1.4\%, at 4500\,d), per distance at most 5/246
(2.0\%, at 4\,kpc). The exceedances cluster at 3000--4500\,d, where the partial-orbit shape is most
ambiguous. The measured coverage holds only if the true $M_1$ lies within $e^{\pm0.5}$ of the assumed value, and these trials have it at the centre of that range.

\item \textbf{Coverage with the DR4 primary-mass rule.} Re-measured on the 19\,104 detected trials of selection
function v2 (Sect.~\ref{sec:expected}) with the MIST
rule for $M_{1,\rm low}$ of the DR4 run, the limit exceeds the true mass in 1.02\% of them and in at most 2.08\%
in any one-dimensional bin (Table~\ref{tab:mistcov}).
A limit below $3\msun$ cannot exceed the true mass here, because every simulated companion has $M_2\ge5\msun$. The rate that matters for a list of
candidates is therefore the one among trials with $\mtwomin>3\msun$: 1.9\% (194 of 10\,146; 95\% interval 1.65--2.20\%), and 4.1\% (3.35--5.07\%) for the
$0.8\msun$ dwarfs, close to the nominal 5\%. For $G<17$ these rates are 1.5\% and 3.0\%. Of the 194 cells with at least 20 candidates, 15 exceed 5\%, none significantly.
In these trials the true $M_1$ lies inside the assumed range. In the worst case that the range allows, $M_{1,\rm low}$ equal to the true mass, the same trials give 3.3\% of the candidates
(351 of 10\,794) and 4.9\% (4.1--5.9\%) for the $0.8\msun$ dwarfs, so the nominal rate is then used up for the lightest primaries.
The number of candidates depends on the rule: 10\,146 with the MIST rule, 10\,059 with the $e^{-2\sigma}$ rule. The simulated parallaxes have no zero-point error (Sect.~\ref{sec:discussion}).

\item \textbf{Coverage near the threshold.} The BH3 test has a high signal-to-noise ratio, so I also
examined the weakest detections among the 20\,480 trials of selection function v2 (Sect.~\ref{sec:expected}): among the 609 detections with
$53\le\dchi<100$ the lower limit exceeded the true mass in 4 (0.7\%; 95\% upper limit about 1.5\%), against
0.9--1.0\% at higher $\dchi$ (14 of 1465 at 100--300, 160 of 17\,030 above 300). These rates are low because most weak detections have a limit below $3\msun$.
Among candidates the limit is less reliable the weaker the signal. With the MIST rule it exceeds the true mass in 5 of 17 candidates (29\%; 95\% interval 10--56\%) at $\dchi=53$--100,
in 13 of 116 (11\%; 6--18\%) at 100--300, in 20 of 393 (5.1\%; 3.1--7.8\%) at 300--1000 and in 156 of 9620 (1.6\%) above 1000. Together, 7.2\% (5.2--9.8\%) of the candidates with $\dchi<1000$ fail,
so the limit of a weak candidate is not a 95\% limit. All 38 of these failures remain when the limit is computed by brute force (Sect.~\ref{sec:bruteforce}). All 38 have $G>17$, fainter than the range of the DR4 search. At $G<17$ the grid holds only 13 candidates with $\dchi<1000$; none fails, but the 95\% interval reaches 25\%, so the limit is not shown to hold for weak candidates there either.
\item \textbf{Population-weighted coverage.} Weighting the same trials by the four \citet{Mapelli2026}
populations keeps the exceedance rates among detections and among vetted candidates of a $G<17$ search at the
per-cent level; limits of vetted stars fainter than $G=17$ are not 95\% limits.

\item \textbf{False alarms.} Non-BH systems (dark 1.4\msun, luminous 0.5 and 1\msun) flagged as
candidates drop from 28/1440 to \textbf{0/1440} (95\% upper limit 0.2\%); 384 of 480 dark
$1.4\msun$ orbits are detected, but none becomes a candidate. Wide binaries with $P=2\times10^4$--$10^6$\,d
give no candidate among 512 systems (95\% upper limit 0.58\% per system).

\item \textbf{Cost.} Up to 2\,kpc the threshold removes no candidate. At 4\,kpc it removes 13 of 78;
12 of them had best periods of 104--806\,d for true periods of 1000--10\,000\,d (genuine BHs with a
spurious short-period solution), and in 7 of these the limit exceeded the true mass. At this distance the
threshold therefore removes more coverage failures than valid candidates.
\end{itemize}

\begin{table}
\centering
\caption{Coverage of the 95\% lower limit with the $e^{-2\sigma}$ rule (used for the selection function) and the DR4 (MIST) rule of Sect.~\ref{sec:limit}: fraction of
the 19\,104 detected selection-function trials whose limit exceeds the true $M_2$, overall and in the worst bin
of each kind (worst bins: 2700--3500\,d, 3\,kpc, $M_2=40\msun$, $0.8\msun$ dwarfs for both rules). Last column: the same for the
10\,146 of these trials that are candidates (worst period bin 5000--8000\,d).}
\label{tab:mistcov}
\setlength{\tabcolsep}{3pt}
\begin{tabular}{lccc}
\toprule
 & $e^{-2\sigma}$ rule & MIST & candidates\\
\midrule
all detected trials & 0.93\% & 1.02\% & 1.91\%\\
worst period bin & 1.39\% & 1.41\% & 2.54\%\\
worst distance bin & 1.16\% & 1.25\% & 2.75\%\\
worst $M_2$ bin & 1.46\% & 1.59\% & 2.35\%\\
worst primary type & 1.82\% & 2.08\% & 4.15\%\\
\bottomrule
\end{tabular}
\end{table}

At 1\,kpc (Supplement~S10) detection is easy
(3--20\msun dark companions are detected in 94--100\% of trials at every period up to 1\,kpc); what limits
recognition is the \emph{mass} limit. At long periods a shorter, smaller orbit also fits the arc, and this cheapest
solution sets the limit. In practice the method recognises $M_2\gtrsim4$--5\msun; a $3\msun$ BH is
never a candidate because of the conservative $M_1$. \citet{Shui2026} find no companion between about 2.3 and 6.4\msun\
among 1899 vetted DR4 binaries, so this blind spot may hold few real systems.

\section{Robustness to realistic noise}\label{sec:robust}
Details of the noise diagnostics, the correlation-time scan and the excess-noise estimator are given in Supplement~S5.

\subsection{Sensitivity of the threshold}
If the reported \emph{errors} are too small by a fraction $\epsilon$, i.e.\ the variances by a factor $\rho=(1+\epsilon)^2$, every
$\Delta\chi^2$ is multiplied by $\rho$ (the fit is linear in the data and $\Delta\chi^2$ is quadratic) and the false-detection
probability becomes $S(53/\rho)$. If $\rho$ varies between the transits of one star, $S(53/\rho_{\max})$ and $S(53/\rho_{\min})$
bracket it (Anderson's inequality for symmetric convex sets). With the faint-sample tail model
(Fig.~\ref{fig:noise}a; 60\,000-star fit, $k=11.09$, $m=2.89$, as for the DR4 rule) the nominal rate is $5.6\times10^{-7}$; errors under-reported by 5, 10 and
15\% give $4.3\times10^{-6}$ ($\times7.7$), $2.4\times10^{-5}$ ($\times43$) and $1.1\times10^{-4}$
($\approx\times190$). The variance scale must therefore be known to a few per cent before the
threshold is meaningful. Error inflation, however, cannot fix two other failure modes: outliers
(a change of shape of the error distribution) and temporally correlated noise.

\subsection{A paired noise diagnostic}\label{sec:diagnostic}
In real data the tail cannot be measured directly, because genuine binaries populate it, but the
\emph{body} (median) of the $\dchi$ distribution of a control sample can. The control sample must
be selected without reference to RUWE, which is computed from the same residuals. On release day it is drawn in
each 1-mag slice from $G=10$ to 19 as the first 300 sources in the catalogue's \texttt{random\_index} order, a random
subsample that follows the catalogue's sky density (no sky tiling), and stars with fewer than 15 transits are
dropped. For every
control star I compute three values of $\dchi$: from the real data; from a \emph{noise twin}
with identical times, scan angles and reported errors but measurements drawn from my noise model
(a paired comparison that does not rely on the simulated scan law); and from \emph{shuffled}
single-star residuals, which preserve the real error distribution (scale and outliers) but destroy
temporal order. The ratio of medians real/twin tests the noise model; real/shuffled tests for
temporal structure. The decision uses the bootstrap 95\% interval of each ratio and is taken in this order:
``correlated'' if the lower end of the real/shuffled interval is above 1; otherwise ``distribution'' if the lower end
of the real/twin interval is above 1; ``conservative'' (errors over-inflated: safe, less sensitive) if the upper end of
the real/twin interval is below 1; and ``ok'' otherwise. Because the five single-star parameters are free in each fit, the twin and the
shuffled data contain only noise.

\begin{figure*}
\centering
\includegraphics[width=\textwidth]{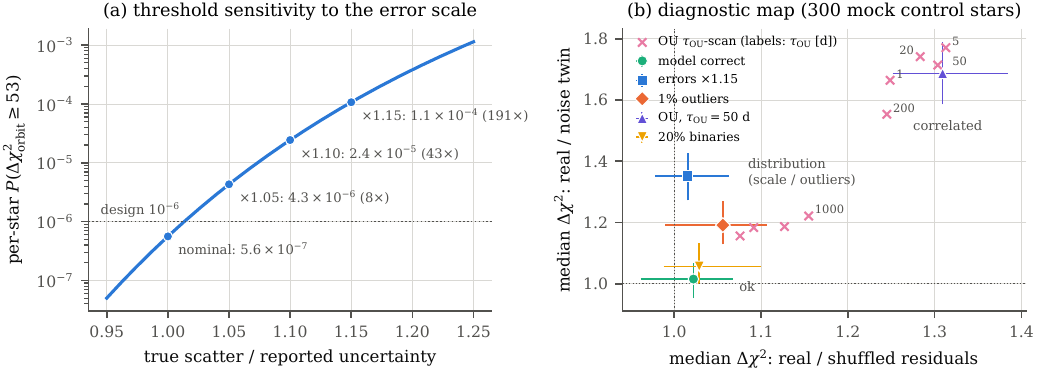}
\caption{Noise robustness. (a) Per-star false-detection probability at the fixed threshold 53 as a
function of the ratio of true scatter to reported uncertainty, from the faint-sample tail model of the
60\,000-star run ($k=11.09$, $m=2.89$). (b) Diagnostic map for 300 mock control stars: ratio of median $\dchi$ of the real
data to its noise twin versus to its shuffled residuals, with bootstrap 95\% intervals, for five
simulated realities; crosses show the Ornstein--Uhlenbeck $\tau_{\rm OU}$ scan (250 stars; labels: $\tau_{\rm OU}$ in days
at full amplitude; unlabelled: half amplitude).
Small errors in the reported uncertainties raise the false-alarm rate steeply,
which is why the DR4 run checks the noise before it applies the threshold.}
\label{fig:noise}
\end{figure*}

I tested the diagnostic on 300 mock control stars ($G\sim U(13,19)$, GOST, 9\% loss) in five
realities that carry, except for the first and last, the same extra variance ($+32\%$ on average; the median
$\chi^2_{\rm red}$ in Table~\ref{tab:diag} differs because outliers are concentrated in few stars): the model
is correct; errors are $\times1.15$; 1\% of transits receive an additional error drawn from a Gaussian with a standard deviation of $5.8\sigma$ (``$5.8\sigma$ outliers''); an
Ornstein--Uhlenbeck sky offset with correlation time $\tau_{\rm OU}=50$\,d \citep{UhlenbeckOrnstein1930} at $0.57\sigma$
along scan; 20\% of stars have luminous companions. Results (Table~\ref{tab:diag},
Fig.~\ref{fig:noise}b): every reality is classified correctly, also in each of three $G$ slices of
$\sim100$ stars. The decision is taken on the median, because the 90th percentile is shifted by
binaries (1.13) and would have produced a false ``distribution'' diagnosis. Outliers and a pure scale error are further separated by a robust tail statistic and a scale-model fit.

\begin{table*}
\centering
\caption{Paired noise diagnostic on 300 mock control stars. Ratios of
median $\dchi$ with bootstrap 95\% intervals; last column: stars with $\dchi\ge53$ (real data /
shuffled). The twin sample has no star above 53 (maximum 34.2). $\chi^2_{\rm red}$: median over stars; the $|z|>4$ fractions of
the first row and of the twin are two samples of the same null ($\sim3$ and $\sim7$ of $\sim21\,000$ residuals).}
\label{tab:diag}
\small
\begin{tabular}{lccccc}
\toprule
Reality & $\chi^2_{\rm red}$ & real/twin & real/shuffled & $|z|>4$ frac. & $\ge53$ \\
\midrule
model correct & 0.99 & 1.02 [0.96, 1.07] & 1.02 [0.96, 1.07] & $1.2\times10^{-4}$ & 0 / 0\\
errors $\times1.15$ & 1.31 & 1.35 [1.28, 1.42] & 1.02 [0.98, 1.06] & $1.6\times10^{-4}$ & 0 / 0\\
1\% outliers ($5.8\sigma$) & 1.11 & 1.19 [1.13, 1.27] & 1.06 [0.99, 1.11] & $4.6\times10^{-3}$ & 15 / 18\\
correlated ($\tau_{\rm OU}=50$\,d) & 1.26 & 1.69 [1.58, 1.79] & 1.31 [1.25, 1.39] & $1.6\times10^{-4}$ & 3 / 0\\
20\% binaries & 1.01 & 1.06 [1.00, 1.13] & 1.03 [0.99, 1.10] & $3.1\times10^{-4}$ & 14 / 11\\
\bottomrule
\end{tabular}
\end{table*}

\paragraph{Correlated noise.} The diagnostic separates correlated noise reliably only at larger amplitudes.
Correlated noise is the most dangerous failure, because no correction derived from the error distribution removes it; if it is detected in DR4, the scan stops.
I do not instead continue on a restricted subset with a rescaled $\tau$: the tail model, the threshold and the coverage
were all calibrated under uncorrelated noise, and a rescaled $\tau$ would have no calibration behind it. The remedy is a
correlated-noise term (e.g.\ an Ornstein--Uhlenbeck or Gaussian-process model) in the likelihood with the threshold
recalibrated under it; the DR4-ready Bayesian code of \citet{Hobbs2026} also assumes uncorrelated noise and names
this as one of its main limitations.

\subsection{Excess noise at \texorpdfstring{$G<13$}{G<13} and the DR4 error rule}
At $G<13$ the reported errors miss an excess noise. I estimate it per magnitude slice with a two-component mixture model fitted to the single-star $\chi^2_{\rm red}$ distribution of a control sample; the estimator, its tests on mock data and a comparison of inflation rules (Table~S1) are given in the supplement.

\paragraph{Error rule adopted for DR4.} The release-day pipeline fixes the rule. In each 1-mag slice of
the RUWE-blind control sample ($G=10$--19, at least 30 stars, otherwise the default rule) the mixture model is
fitted twice, with an additive term (errors $\sqrt{\sigma^2+a^2}$) and with a scale factor (errors $s\sigma$), and
each form receives its bootstrap 95\% upper value ($a_{\rm up}$ and $s_{\rm up}\ge1$; 200 resamples). Detection,
the threshold and candidate selection use the form with the larger likelihood, applied to every target in that
slice.

The paired diagnostic is then run with this rule after within-visit clipping. If it reads ``ok'' or ``conservative'',
outliers are left to clipping and the influence veto. If it reads ``distribution'' (overall or in any slice), the
scan stops when outliers survive clipping (a real/twin ratio above 3 in the fraction of MAD-scaled residuals beyond
$4\sigma$; a constant of the archived code that was not calibrated on simulations and not stated in the first version of the paper; it also stops the 1\% outlier reality of
Table~\ref{tab:diag}, Sect.~\ref{sec:dr4}; Supplement~S16); otherwise the
scale form is used in every slice and the scan proceeds only if the repeated diagnostic reads ``ok''. The threshold
is not refitted. Correlated noise or fewer than 30 control stars in total also stop the scan.

Which form gives the more conservative mass limit is not known in general (for BH3 the scale form gives slightly higher limits;
Table~\ref{tab:bh3}, Sect.~\ref{sec:prerelease}), so for every candidate both forms are computed: the orbit is
refitted with the errors of the other form and the smaller of the two limits is reported.

The search covers $10\le G<17$ with no distance cut by default: the selection function imposes only $G<17$
(Sect.~\ref{sec:expected}), and a catalogue-parallax cut would also remove stars inside the nominal distance whose
parallax scatters low. Brighter stars would receive the rule of
the $G=10$--11 slice, which HD~114762 ($G=7.2$, within-transit $\chi^2_{\rm red}=9.83$ in the pre-release,
Sect.~\ref{sec:prerelease}) shows to be inadequate, so they are not searched.

\paragraph{Independent null test and per-star error scaling.} The zero-companion systems of the mock DR4 catalogue
of \citet{Yahalomi2026}, made with another team's scan law and noise generator, give a null that my simulator did
not produce. In each of two shards with no star in common (A and B, with 14\,731 and 15\,288 stars at
$10\le G<17$ in DR3 and $N\ge40$) I ran the noise stage of the release-day pipeline on 300 control stars with the
reported errors and fitted 2000 further stars (Table~\ref{tab:epo}). With the true per-star noise of the catalogue the threshold
holds in both shards.

With the reported errors, in shard A the pipeline diagnoses an error-scale problem
(median $\chi^2_{\rm red}=1.48$), adopts the scale form (factors 1.53, 1.70 and 1.26 at $G=10$--11, 11--12 and
12--13), and the repeated diagnostic reads ok; in shard B the diagnostic reads ok at once. Yet in each shard one
star exceeds the selection-function threshold of 53, though not the thresholds of the DR4 run. In this catalogue
the ratio of true to reported noise varies from star to star within a slice (2.52 for the star of shard A,
against the factor 1.53 of its slice); a per-slice rule cannot follow this, and the diagnostic, which compares
distributions, does not see it. A spread statistic added afterwards flags shard A but not shard B,
so no control-sample statistic can be relied on to catch this failure.

The DR4 pipeline therefore adds a per-star step that does not depend on the diagnostic. After the fit, the errors of
every star whose best orbit has $\chi^2/(N-12)>1$ are multiplied by the square root of this value and the star is
refitted. A constant factor does not move the best solution, so the step divides $\dchi$ by this value and
widens the acceptance region: it can only lower $\dchi$ and the mass limit.

The step was introduced after shard A. Shard B is a replication whose criteria were fixed before it was run: no star may reach 53 with the
reported errors, the rule and the per-star step, and none with the true noise. Both criteria are met
(Table~\ref{tab:epo}). With the true noise the step lowers $\dchi$ by more than 10\% in 174
of the 2000 null stars of shard A. Refitting every selection-function candidate with the step removes about 0.6\%
of the vetted trials (Supplement~S13); marginal detections are rare there, and of the 17 candidates with
$\dchi<100$ it removes 2. The
step could also suppress a real signal that the orbit model does not describe (a triple, for example), so stars
that pass the threshold only without it are listed in a separate table with their unscaled $\dchi$; they are not
candidates, but natural targets for a model with an extra component or for radial velocities.

\begin{table}
\centering
\caption{Independent null test on the zero-companion systems of the mock catalogue of \citet{Yahalomi2026}:
$\dchi$ of 2000 stars per shard. ``True'': the catalogue's per-star noise; ``reported'': reported errors with
the DR4 error rule and within-visit clipping; ``+ per-star'': with the per-star error scaling. For 0 of 2000
the one-sided 95\% upper limit on the per-star rate is $1.50\times10^{-3}$ ($2.37\times10^{-3}$ for 1 of 2000).
Shard B was run after the per-star step had been fixed.}
\label{tab:epo}
\begin{tabular}{llcccc}
\toprule
shard & errors & median & largest & $\ge40$ & $\ge53$\\
\midrule
A & true & 15.08 & 38.41 & 0 & 0\\
A & true + per-star & 14.80 & 35.21 & 0 & 0\\
A & reported & 13.98 & 54.30 & 5 & 1\\
A & reported + per-star & 13.77 & 35.51 & 0 & 0\\
B & true & 14.03 & 38.14 & 0 & 0\\
B & true + per-star & 13.77 & 35.69 & 0 & 0\\
B & reported & 12.76 & 53.21 & 3 & 1\\
B & reported + per-star & 12.57 & 36.30 & 0 & 0\\
\bottomrule
\end{tabular}
\end{table}

\subsection{Outlier protection}\label{sec:outliers}
1\% outliers produce spurious detections in 15/300 stars (Table~\ref{tab:diag}): a highly eccentric
short-period orbit places its periastron spike on a single bad measurement. I add two layers.
(1) \emph{Within-visit clipping}: \textit{Gaia} observes a star in visits (the two fields of view
106.5\,min apart, consecutive spins 6\,h apart) during which neither the stellar motion nor an
orbit with $P\ge100$\,d changes appreciably; a transit deviating from its neighbours within
0.3\,d by more than $4\sigma$ is removed. Smooth orbital signal is not clipped. About 22\% of simulated transits (16\% in the DR4 control stars) are alone in their visit and cannot be checked. (2) An
\emph{influence veto} for detected stars only: the visit with the largest contribution to $\dchi$
is removed and the star refitted, twice; the detection must survive each step. A genuine orbit
spreads its $\Delta\chi^2$ over many visits, a spurious one concentrates it in one or two. Since the
veto can only remove detections, it cannot raise the false-alarm rate.

\begin{figure*}
\centering
\includegraphics[width=\textwidth]{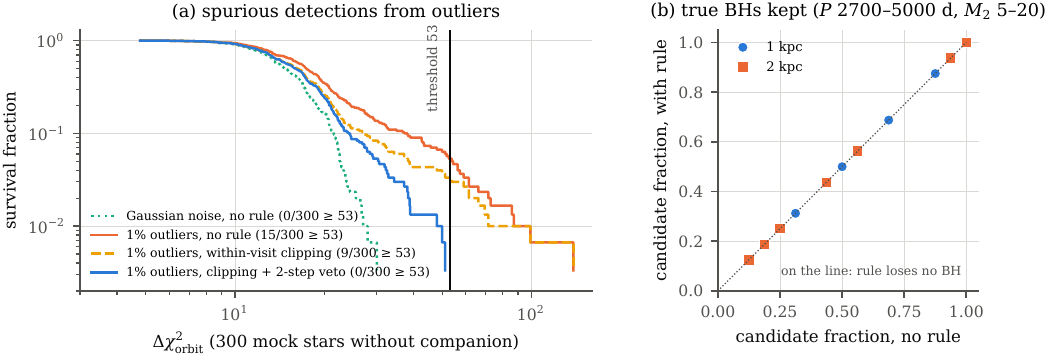}
\caption{Outlier protection. (a) Survival function of $\dchi$ for 300 companion-free mock stars with
Gaussian noise and with 1\% of $5.8\sigma$ outliers, before and after within-visit clipping and the
two-step influence veto; numbers of spurious detections are given in the legend. (b) Candidate
fraction in 18 target-region cells ($P=2700$, 4000, 5000\,d; $M_2=5$, 10, 20\msun; 16 trials each) without
and with the rule; all points lie on the diagonal (159 candidates in both cases).}
\label{fig:outliers}
\end{figure*}

Results (Fig.~\ref{fig:outliers}): spurious detections fall from 15 to 9 (clipping) to 0 (clipping
and veto); in an independent sample from 14 to 4 to 0; for correlated noise from 3 to 3 to 0. When
the noise model is correct, clipping touches one of 300 stars and leaves the median $\dchi$
unchanged (14.77), so the threshold need not be recalibrated. No real signal is lost: BH3 real data
(0 transits clipped, $\mtwomin=30.84\msun$, 30.82 and 30.81 after the two veto steps), 16/16 BH1-like
and 16/16 BH2-like systems, and 159/159 candidates in the target region ($P=2700$--5000\,d,
$M_2=5$--20\msun, 1 and 2\,kpc).

A heavy-tailed noise family was tested as well: 2000 companion-free stars at
$G=13$--17 each with Student-$t$ noise of $\nu=3$ and $\nu=5$ degrees of freedom, scaled to the reported variance
so that only the shape of the distribution is wrong. After within-visit
clipping 13 ($\nu=3$) and 5 ($\nu=5$) stars reach $\dchi\ge53$, all at the eccentricity edge of the grid, the
signature of a periastron spike on single deviant transits. The per-star error scaling (Sect.~\ref{sec:robust})
leaves 9 and 0, and the influence veto removes the remaining 9, of which 6 would otherwise have been candidates.

I did not adopt a Student-$t$ or Huber likelihood instead, as
\citet{Hobbs2026} do: for a fixed shape the Gaussian likelihood keeps the Thiele--Innes solve linear and the accepted
region an exact ellipsoid, which the certified bound of Sect.~\ref{sec:limit} requires, whereas a robust likelihood
needs iteratively reweighted fits per shape and a recalibration of the threshold and of the coverage. This is a choice of the archived method, not a necessity:
the separate search of Sect.~\ref{sec:dr4} uses a Student-$t$ limit as an additional cut, without the certificate (Supplement~S16). On DR4 the
outliers are as frequent as in the simulated 1\% outlier reality but cluster within visits, and an empirical threshold
from the control stars failed its own tests (Sect.~\ref{sec:dr4}), so the archived search ends there. A search with the Gaussian likelihood needs at least the stricter
candidate rules of Sect.~\ref{sec:dr4}; a robust likelihood with its own calibrated threshold would remove the cause.

The veto's effect on genuine orbits
just above threshold ($\dchi\approx53$--100) is included in selection function v2, which applies the veto to every
trial with $\dchi<1000$ and to a random 4\% of the others (Sect.~\ref{sec:expected}; all 418 audited trials with
$\dchi\ge1000$ survive it, a loss rate below 0.71\% at 95\% confidence).

\subsection{Luminous companions and dust}\label{sec:vetting}
A luminous companion reduces the photocentre orbit, $a_0=a\,(M_2/M_{\rm tot}-L_2/L_{\rm tot})$, so,
whenever $L_2/L_{\rm tot}\le2M_2/M_{\rm tot}$ (always the case for main-sequence companions),
$|a_0|\le aM_2/M_{\rm tot}$ and the mass function $f_{\rm min}$ derived for a dark companion remains a valid lower limit. The limit on $M_2$ itself also needs a valid $M_{1,\rm low}$,
which the added light can raise; I have not quantified this effect (Supplement~S13). The question is whether that mass could hide
in ordinary stars. Following \citet{Shahaf2019,Shahaf2023}, whose triage is now applied to the DR4 orbits \citep{Shahaf2026}, I test a single main-sequence star, an
inner binary ($n=2$, a triple) and two inner binaries ($n=4$), using equal-mass components (the
faintest split) from the \citet{PecautMamajek2013} sequence made 1\,mag fainter as a margin. A
scenario is excluded if its maximum mass function over the companion mass and
$M_1\in[M_1e^{-2\sigma},M_1e^{2\sigma}]$ is below $f_{\rm min}$ (with the MIST rule this interval is
$[M_{1,\rm low},M_{1,\rm low}e^{4\sigma}]\supseteq[M_{1,\rm low},M_{1,\rm up}]$; $e^{\pm0.5}$ under the $e^{-2\sigma}$ rule). The test needs the brightest possible
absolute magnitude, i.e.\ the smallest parallax and the largest plausible extinction: I use a
conservative $A_G$ upper value from Bayestar19 \citep{Green2019} for $\delta>-30^\circ$, else the
three-dimensional map of \citet{Vergely2022} scaled by 1.5 (calibrated against Bayestar in the
north), else two-dimensional SFD/TGE columns \citep{SFD1998,Delchambre2023} without the
\citet{SchlaflyFinkbeiner2011} rescaling, and a colour bound; $A_G/A_0$ follows
\citet{Babusiaux2018} evaluated at the bluest allowed intrinsic colour.
Gaia~BH1, BH2 and BH3 pass this test with the brightest plausible magnitudes. The role of extinction, giants, inner
compact-object pairs and the inner mass ratio of a triple are discussed in Supplement~S14.

Four further modules (a coarse class from a 95\% upper limit on $M_2$, a resolved-pair test, a prediction check
against DR3 and Hipparcos astrometry, and a neighbour test for common-mode systematics) are described in the same
supplement; none enters the expected numbers.

\section{Application to real data: Gaia BH3}\label{sec:bh3}

\subsection{The 2024 epoch-astrometry file}
\begin{figure*}
\centering
\includegraphics[width=\textwidth]{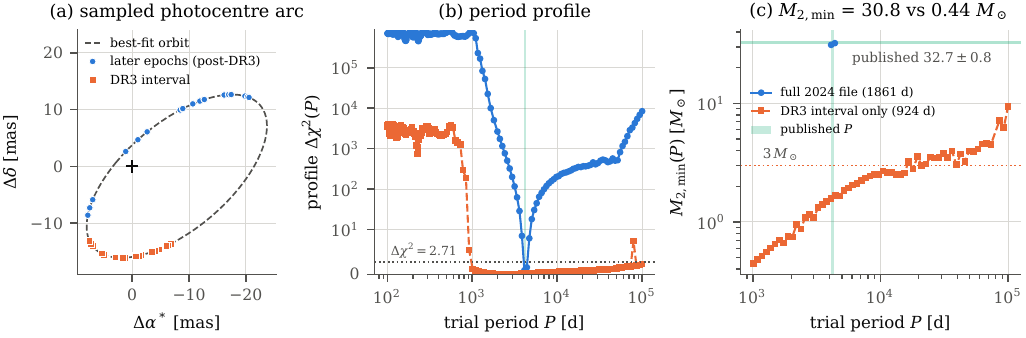}
\caption{Gaia~BH3 in its real pre-DR4 epoch astrometry (2024 ESA file, $+0.04$\,mas excess noise).
(a) Best-fit photocentre orbit ($a_0=27.4$\,mas) and the model positions at the 71 observed epochs;
squares fall in the DR3 interval. (b) Profile $\Delta\chi^2(P)$ for the full file and the DR3 interval;
the dotted line is the 95\% acceptance level, the band the published period. (c) Lower limit on $M_2$ at
each trial period among accepted shapes. With DR3-length data the accepted valley extends from
$\sim1000$\,d to $10^5$\,d and its short-period end allows $0.44\msun$; with the full data only
$P\approx4100$--4300\,d is accepted and $\mtwomin=30.8\msun$ (published $32.7\pm0.8$, band).}
\label{fig:bh3}
\end{figure*}

With the discovery of Gaia~BH3, ESA released its pre-DR4 CCD-level epoch astrometry
\citep{Panuzzo2024}. The file contains 622 CCD measurements; after removing the 23 flagged as
outliers, 599 measurements form 71 transits spanning 1861\,d, 44\% of the $\sim4200$\,d period,
with periastron (27 February 2018) inside the data, a partial orbit of the kind studied here
(Fig.~\ref{fig:bh3}a).

\paragraph{Noise.} The median reported CCD error, 0.136\,mas, agrees with the Holl table (0.133\,mas at
$G=11.23$). CCDs within a transit scatter consistently with their errors ($\chi^2_{\rm red}=0.83$),
but between transits the best orbit leaves $\chi^2_{\rm red}=1.76$: an error common to all CCDs of a
transit is missing. Adding 0.04\,mas per transit \citep{ElBadry2024gaiamock} gives
$\chi^2_{\rm red}=0.90$, an independent confirmation that extra noise is present in the data but not
in the reported errors at this magnitude.

\begin{table*}
\centering
\caption{Gaia~BH3 lower limits from the 2024 epoch file ($M_1=0.76\msun$, $\sigma_{\ln M_1}=0.25$
unless stated). Published in 2024 \citep{Panuzzo2024}: $M_2=32.70\pm0.82\msun$ (astrometry and radial velocities); astrometry-only orbit
$P=4194.7\pm112.3$\,d, $e=0.7262$. DR4 \citep{GaiaMazeh2026}: $M_2=31.11^{+0.62}_{-0.60}\msun$, $P=4400$\,d.}
\label{tab:bh3}
\begin{tabular}{lccccc}
\toprule
Setting & $N_{\rm tr}$ & $\mtwomin$ [\Msun] & best $P$ [d] & best $e$ & $\chi^2_{\rm red}$\\
\midrule
reported errors & 71 & 31.53 & 4140 & 0.724 & 1.76\\
$+0.04$\,mas (default) & 71 & \textbf{30.84} & 4140 & 0.724 & 0.90\\
errors $\times1.33$ & 71 & 31.22 & 4140 & 0.724 & 1.00\\
$+0.04$\,mas, $\sigma_{M_1}/M_1=0.066$ (published) & 71 & 31.23 & 4140 & 0.724 & 0.90\\
$+0.04$\,mas, threshold from refined minimum & 71 & 30.98 & -- & -- & --\\
DR3 interval only ($+0.04$\,mas) & 40 & \textbf{0.44} & 2460 & 0.950 & 0.75\\
\bottomrule
\end{tabular}
\end{table*}

An independent code check and a Bayesian cross-check with nested sampling, whose 5\% posterior quantile lies between my limit and the published mass, are given in Supplement~S6; for three simulated partial orbits my limit also lies below the Bayesian 5\% quantile, which for long periods depends on the period prior.

\paragraph{Results.} With the full file the method recognises BH3 as a black hole with
$M_2>30.8\msun$, just below the published $32.70\pm0.82\msun$ (Table~\ref{tab:bh3},
Fig.~\ref{fig:bh3}). The DR4 mass is lower, $31.11^{+0.62}_{-0.60}\msun$, which leaves a margin of only $0.3\msun$; three of the variants in
Table~\ref{tab:bh3} exceed this central value, all by less than its $1\sigma$ error. The choice of error-inflation rule changes the limit by $\le2.2\%$. Why the scale form gives the slightly higher limit is analysed in the same supplement; for every candidate both
forms are computed and the smaller limit is reported (Sect.~\ref{sec:robust}). With only the
data that fall in the DR3 interval (924\,d, 40 transits, 22\% of the orbit, before periastron) every
period from $\sim1000$ to $10^5$\,d is acceptable and a $0.44\msun$ companion at the short-period end
of the valley explains the arc (Fig.~\ref{fig:bh3}c). With the settings of the DR4 run (MIST primary-mass rule,
0.05\,mas parallax allowance, clipping and influence veto) the limit from the full file is 28.8\msun{} (Supplement~S7).
The DR3-length data thus do not show that the companion is a black hole; the DR4-length data do.

BH3 is an easy test: its per-transit signal-to-noise is $\sim450$ ($a_0\approx27$\,mas, $\sim0.06$\,mas per
transit), about three times that of a $10\msun$ BH at 1\,kpc with $P\approx4500$\,d, and its periastron
is inside the data with $e=0.73$. It validates the data format, sign conventions, noise treatment
and the consistency of the limit for a partial orbit in one known system (the error-inflation choices were
made while BH3's mass was known); sensitivity near the threshold is tested by the selection function instead.

\subsection{The June 2026 DR4-format pre-release}\label{sec:prerelease}
In June 2026 ESA released epoch astrometry for 12 sources in the DR4 format together with a draft data model \citep{GaiaDR4DataModel}; my reader was tested end to end on it. At the bright end the reported errors appear too small, so an inflation rule is needed at this brightness. With the settings of the DR4 run the inflated BH3 limits are 30.3 and 30.4\msun, below both published masses. With the settings of Table~\ref{tab:bh3}, which have no parallax allowance, they are 32.45 and 32.62\msun:
below the 2024 mass, but above the DR4 mass of 31.1\msun{} by more than twice its error. The method without the allowance is therefore not conservative for this file, and the change of 1.6\msun{} between two reductions of largely the same transits is a systematic error that the confidence level does not include. The three quasars in the release fall inside the simulated pure-noise body. Reader settings, the BH3 limits and a transit-by-transit comparison with the 2024 file are given in Supplement~S7.

\section{Selection function and the DR4 search}\label{sec:selection}

The DR4 run stopped before any target was fitted (Sect.~\ref{sec:dr4}), so all yields in this section are predictions.

\subsection{DR3 versus DR4 data}\label{sec:dr3dr4}
\begin{figure*}
\centering
\includegraphics[width=\textwidth]{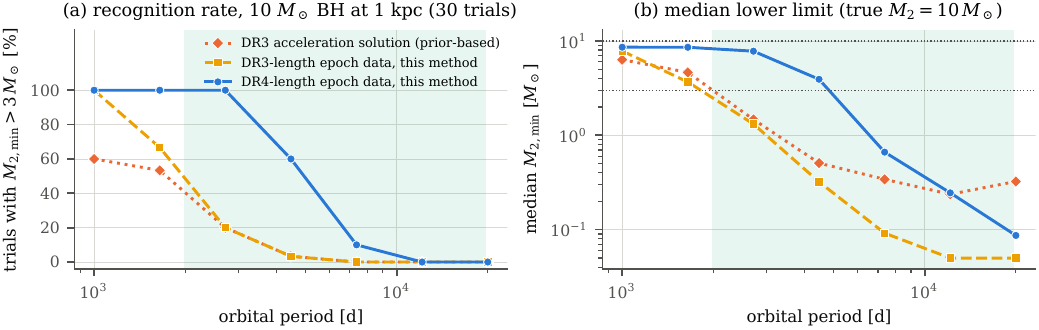}
\caption{Why DR4 epoch data matter: a $10\msun$ dark companion of a $1\msun$ star at 1\,kpc, 30 trials per
period. (a) Fraction of trials with a lower limit above $3\msun$; (b) median lower limit (for the
acceleration method: Bayesian 5th percentile among trials with a solution). Shaded: 1--10 times the DR4
baseline (values in Table~\ref{tab:dr3dr4}); dotted lines in (b): the $3\msun$ candidate limit and the true mass. In the lower part of the shaded
range DR4-length epoch data recognise the BH in about half of the trials or more; DR3-length data and the acceleration solution rarely do.}
\label{fig:dr3dr4}
\end{figure*}

Figure~\ref{fig:dr3dr4} compares, for a $10\msun$ BH around a $1\msun$ star at 1\,kpc (30 trials per
period), three ways of bounding the mass: a Bayesian 5th percentile from a DR3-style acceleration
solution, and my profile limit on epoch data of DR3 and DR4 length. The fractions of trials with
$\mtwomin>3\msun$ are given in Table~\ref{tab:dr3dr4}. DR4-length epoch data recognise the BH in
100\% of trials up to 2714\,d, 60\% at 4472\,d (40\% in an independent rerun) and 10\% at 7368\,d; DR3-length data reach only 20\%
at 2714\,d. In 210 DR4 trials with a $0.6\msun$ stellar companion (treated as dark) the limit never
exceeded 3\msun{} or the true mass. For the $10\msun$ BH the DR4 limit exceeded the true mass in 2 of
210 trials (13.5 and 11.2\msun, both at 4472\,d; brute force gives 13.6 and 11.4\msun{} and the true shape
lies at $\Delta\chi^2=5.21$ and 5.25, which a $\chi^2_3$ variable exceeds in 16\% of cases), within the allowance of a 95\% limit.

\begin{table*}
\centering
\caption{Median lower limit [\Msun] and fraction of 30 trials with $\mtwomin>3\msun$ for a $10\msun$ dark
companion of a $1\msun$ star at 1\,kpc (GOST, Holl noise, 9\% loss).
Limits without the detection threshold of Sect.~\ref{sec:lee} (in an independent rerun with new random numbers $\tau=53$ removes none of the 167 limits above $3\msun$; its fractions differ from these by up to 20 percentage points, as expected for 30 trials) and with $e\sim U(0,0.6)$; 0.05 is the lower edge of the mass range.
DR3 acceleration: number of trials with an acceleration solution in brackets.}
\label{tab:dr3dr4}
\small
\begin{tabular}{rccc}
\toprule
$P$ [d] & DR3 acceleration & DR3-length epoch & DR4-length epoch\\
\midrule
1000 & 6.33 (60\%; 18/30) & 7.82 (100\%) & 8.59 (100\%)\\
1648 & 4.64 (53\%; 27/30) & 3.67 (67\%) & 8.57 (100\%)\\
2714 & 1.47 (20\%; 29/30) & 1.32 (20\%) & 7.79 (100\%)\\
4472 & 0.51 (3\%; 29/30) & 0.32 (3\%) & 3.92 (60\%)\\
7368 & 0.34 (0\%; 19/30) & 0.09 (0\%) & 0.66 (10\%)\\
12\,139 & 0.24 (0\%; 6/30) & 0.05 (0\%) & 0.25 (0\%)\\
20\,000 & 0.32 (0\%; 4/30) & 0.05 (0\%) & 0.09 (0\%)\\
\bottomrule
\end{tabular}
\end{table*}

\subsection{Fitting speed and data access}
A two-stage cascade fits $10^5$ stars in hours on one desktop CPU, whereas downloading their epoch data through DataLink takes 7--69\,h at the measured rates and becomes prohibitive for larger samples (rates and run times in Supplement~S8). Bulk access through partner data centres or ESA's large-product service is therefore a prerequisite for a deeper search.

\subsection{Catalogue-level prefilter}\label{sec:prefilter}
The epoch data of all $\sim2.8\times10^9$ sources cannot be downloaded, so a catalogue-level
prefilter is required. I simulated the DR4 catalogue statistics (RUWE, astrometric excess noise
[AEN], proper motion) of BH systems that my full fit recognises and ranked them against the DR3 sky distribution of
$1.53\times10^8$ sources at $G=12$--17. The training sample has $P$ log-uniform in each
window, $M_2=5$--20\msun{} and main-sequence $M_1=0.8$--1.5\msun, both log-uniform, uniform in volume at
1--3\,kpc, no extinction and $G<17$. The expected numbers of
Sect.~\ref{sec:expected} also include targets at $G<12$, whose few million sources change the catalogue threshold
by $<0.1$ in $\dchi$.

\begin{figure*}
\centering
\includegraphics[width=\textwidth]{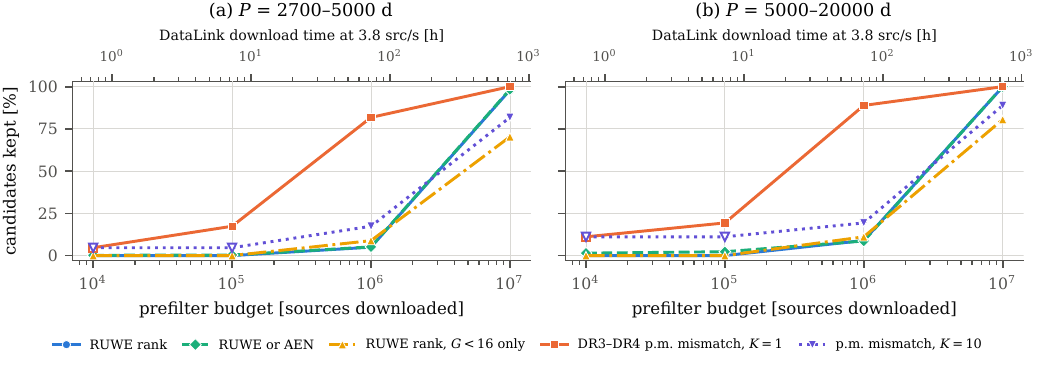}
\caption{Completeness of catalogue-level prefilters at fixed download budgets for systems that the
full fit recognises, in two period windows. ``$G<16$ only'': the RUWE ranking restricted to brighter stars, whose budget goes further. Open symbols are upper limits. Top axis: DataLink download time at the best measured rate
(3.8 sources\,s$^{-1}$); under load the rate was 6--10 times lower. The proper-motion mismatch statistic
is shown for two contamination scalings $K$ (see text; values in
Table~\ref{tab:prefilter}). At budgets of order $10^6$ sources a RUWE ranking misses most systems, while the
proper-motion mismatch keeps most of them if the contamination is as modelled ($K=1$).}
\label{fig:prefilter}
\end{figure*}

Figure~\ref{fig:prefilter} and Table~\ref{tab:prefilter} show the completeness at fixed download budgets. Selecting the
largest RUWE values recovers few systems: the five-parameter solution absorbs most of a long-period partial orbit,
so the median RUWE of simulated BH systems in these windows is only 2.5 at $P=2700$--5000\,d and 1.2 at 5000--20\,000\,d,
and a $10^6$-source RUWE budget recovers 5\% and 9\% of the recognised systems, whose median RUWE is 3.58 and
4.04. The 9\% rests on only $\approx36$ systems, of which about three are recovered (95\% interval roughly 2--22\%). These fractions hold for the training sample, uniform in volume at 1--3\,kpc. Weighted by the population models of Sect.~\ref{sec:expected}, which
include nearer systems with larger angular orbits, the same budget keeps 27--36\% of the yield of a complete search (Table~\ref{tab:expected}, Supplement~S10). Both yields stop at 3\,kpc; extended to 15\,kpc, where the prefilter retains nothing more, the fraction falls to $\sim20\%$.

The completeness rises steeply with the budget: 50\% needs $3.8\times10^6$ and $3.3\times10^6$ sources, or RUWE
thresholds of about 3.6 and 4.0, and 90\% needs $7.3\times10^6$ and $6.7\times10^6$, or RUWE $\gtrsim2$. The negative result therefore applies to budgets of order $10^6$; a
search that can download $\sim10^7$ sources would recover most systems. This insensitivity is expected:
\citet{Penoyre2020,Penoyre2022} showed that the unit-weight error peaks for periods near the observing
baseline and is suppressed at longer periods, where much of the orbit is absorbed into the proper motion. Restricting to $G<16$ or $G<15$ raises
this to 9--11\% and 20--22\%. Nominal RUWE thresholds for well-behaved single stars in DR4 and DR5
have been derived by \citet{Guerriero2026}; the issue here is the ranking under a fixed budget.

A promising alternative is the mismatch between DR3 and DR4 proper
motions, which are averaged over different arcs of the orbit, analogous to the
\textit{Hipparcos}--\textit{Gaia} proper-motion anomaly \citep{Brandt2021,Kervella2022} and to
calibrated DR2--DR3 differences \citep{Thompson2026}: in my model it recovers 82\% and 89\%
at $10^6$ sources. The statistic is $z^2=\Delta\boldsymbol{\mu}^{\rm T}(\mathsf{C}_3-\mathsf{C}_4)^{-1}\Delta\boldsymbol{\mu}$
for the DR3$-$DR4 proper-motion difference, with the difference covariance of nested estimators, because DR3 data are a
subset of DR4. This assumes that the two releases differ only by their noise. They are processed with different calibrations, and a magnitude-dependent proper-motion offset between them would give whole groups of bright, precise stars a large $z^2$ and could fill the budget. The release-day
query therefore floors the variance difference, subtracts a robust offset and frame rotation in every
1\,mag bin of $G$ and warns if any bin is over-represented; real inter-release offsets were not measured, because the run stopped. The query downloads the top of the ranking, so what is fixed before the data is a budget, not a
threshold on $z^2$; the completeness of this ranking enters the selection function and the expected numbers
of Table~\ref{tab:expected}.

My contaminant model, single-star noise plus 20\% luminous binaries, however underpredicts the real RUWE tail
(RUWE $\ge10$: $6.3\times10^{-3}$ observed vs $1.4\times10^{-4}$ modelled in DR3), so I scale the
number of contaminants by $K=1$, 10, 100 (equivalent to dividing the budget by $K$; Supplement~S9); with $K=10$ the
completeness at $10^6$ drops to 17--19\%.
These guards and a prefilter on DR3-type acceleration solutions are described in Supplement~S9; the latter
keeps a larger share
of the expected vetted candidates than the $10^6$ RUWE-or-AEN prefilter in Table~\ref{tab:expected}, but the number of
DR4 acceleration solutions also requires bulk access. All these numbers must be re-measured on DR4.

\begin{table*}
\centering
\caption{Prefilter completeness (\%) for systems recognised by the full fit, for
$P=2700$--5000\,d / 5000--20\,000\,d ($n\approx260$ and $\approx36$
recognised systems). RUWE: one magnitude-independent threshold. RUWE or AEN: for each period window the best
magnitude-independent threshold pair (Pareto front), interpolated in budget between pairs, hence the small non-zero
values at $10^4$ and $10^5$; Table~\ref{tab:expected} instead uses one fixed pair per budget. Proper-motion mismatch:
the tightest threshold of my grid still selects $2.9\times10^4$ model sources (the contaminant sample has 3000 simulated
binaries), so entries at an effective budget of $10^4$ are upper bounds, marked $\le$.}
\label{tab:prefilter}
\begin{tabular}{rcccc}
\toprule
Budget & RUWE & RUWE or AEN & p.m.\ mismatch ($K=1$) & p.m.\ mismatch ($K=10$)\\
\midrule
$10^4$ & 0 / 0 & 0.2 / 1.5 & $\le5$ / $\le11$ & $\le5$ / $\le11$\\
$10^5$ & 0 / 0 & 0.3 / 2.3 & 17 / 19 & $\le5$ / $\le11$\\
$10^6$ & 5 / 9 & 5 / 9 & 82 / 89 & 17 / 19\\
$10^7$ & 98 / 100 & 98 / 100 & 100 / 100 & 82 / 89\\
\bottomrule
\end{tabular}
\end{table*}

\subsection{Selection function v2 and expected numbers}\label{sec:expected}
The second-generation selection function (v2; the first is the smaller grid of Sect.~\ref{sec:coverage}) chains, for each trial,
simulation $\to$ cascade ($\tau_1=40$) $\to$ full fit $\to$ candidate condition $\to$ luminous-companion
test with the conservative $A_G$ $\to$ influence veto, and stores the catalogue statistics so that any
prefilter can be applied afterwards and joint probabilities
$P(\text{candidate}\wedge\text{vetted}\wedge\text{selected})$ computed. The grid spans period,
companion mass, distance and primary type (main-sequence $M_1=0.8$, 1.0, 1.4\msun{} and a giant), with
64 trials per cell (four eccentricity strata of 16: $e=0$--0.2, 0.2--0.5, 0.5--0.8 and 0.8--0.95; in the
population folding each stratum is weighted by the population's own weight in it, per period band, with $e>0.95$
counted in the last). The grid has five period bands (2000--2700, used only for the
comparison with \citet{Nagarajan2025};
2700--3500, 3500--5000, 5000--8000 and 8000--20\,000\,d), $M_2\in\{5,10,20,40\}\msun$,
$d\in\{0.5,1,2,3\}$\,kpc and the four primary types, i.e.\ 320 cells. All 320 cells were simulated directly, 64 trials each (20\,480 trials, $\approx55$\,s per 32 trials on one CPU
process); no cell is filled from a neighbour. The binomial error of a cell
probability is $\le0.0625$ (median 0.041).

\paragraph{Populations.} I fold the cell table through four populations computed with the SEVN code by \citet{Mapelli2026} (natal-kick prescriptions A, unreduced, and Afb, fallback-reduced; mass-transfer variants BJ and AJlowZ), placed in the Milky Way with a disc model, and through the delayed-supernova realisations of \citet{Chawla2022}. The checks of the cell table and the population inputs are given in Supplement~S10.

\begin{figure*}
\centering
\includegraphics[width=\textwidth]{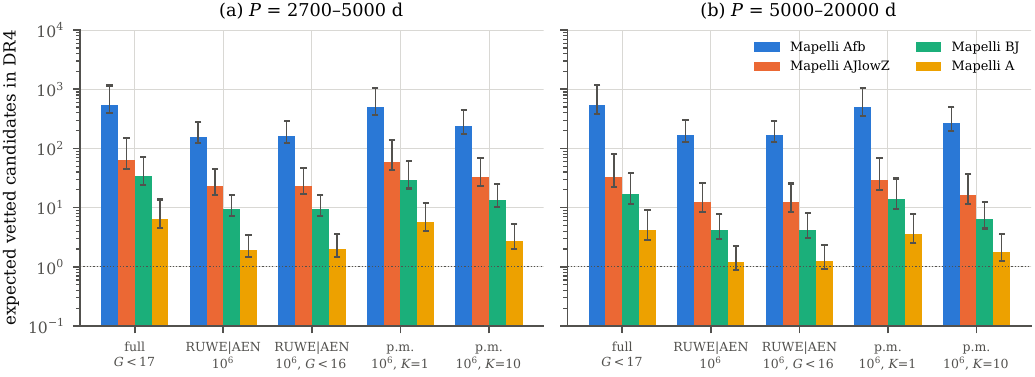}
\caption{Expected number of vetted DR4 candidates (candidate, luminous-companion test passed, influence
veto passed) for four \citet{Mapelli2026} models (kick prescriptions A and Afb, mass-transfer variants BJ and AJlowZ) under five prefilters, in two period windows.
Bars: extinction $A_{\rm up}/1.8$; error bars: from $A_{\rm up}$ (16th percentile) to no extinction (84th
percentile). The $10^5$ RUWE-or-AEN prefilter ($\le0.1$ in all models), the DR3-type acceleration-solution
row of Table~\ref{tab:expected} and the \citet{Chawla2022} population (no vetted candidate) are not shown. Systems beyond the 3\,kpc grid are counted as undetectable
(Sect.~\ref{sec:expected}). Dotted line: one expected candidate.}
\label{fig:expected}
\end{figure*}

\paragraph{Expected numbers.}
Table~\ref{tab:expected} and Fig.~\ref{fig:expected} give the expected number of candidates that
pass the luminous-companion test and the influence veto. The central values use the intermediate
extinction $A_{\rm up}/1.8$; the ranges span the 16th percentile with $A_{\rm up}$ to the 84th percentile
without extinction, including a binomial resampling of the cell probabilities. The extinction assumption dominates
these ranges. The statistical and Monte Carlo components, the empty cells, the systems beyond the 3\,kpc grid and at
$G<10$, and the primary-mass rule of the selection function are quantified in Supplements~S10 and S11; none changes
the conclusions below. For Mapelli
populations the vetting removes almost nothing, because the visible stars are main-sequence dwarfs;
for giants it is the dominant loss (at 1\,kpc, $5\msun$ and 2000--2700\,d: candidate probability 0.93, vetted 0.07).
Almost all the vetted signal lies far above the threshold. In the stored trials of the selection function, the fraction of vetted detections with $53\le\Delta\chi^2<100$ is below $10^{-3}$ for every population I examined, so raising $\tau$ to the 68.7 required for a complete search (Sect.~\ref{sec:lee}) leaves the expected numbers unchanged.
It removes the $\sim10$--30 false candidates that $\tau=53$ would let through.

The ratio Afb\,/\,A is 104--111 under every prefilter that retains targets, so the comparison between kick models is
insensitive to these prefilters. The acceleration-solution row is the exception: there the ratio is 191, because it keeps
84\% of Afb but 46\% of A. Before the release I used the probability of an empty list, $P(0)=e^{-\bar N}$ for an expected number $\bar N$, to measure how well a search could separate the models. It assumes Gaussian noise, no false
candidates and the model's normalisation, which
\citet{Mapelli2026} regard as an order-of-magnitude estimate. An empty list is no longer a likely result of a complete search: four systems of \citet{ElBadry2026long} with $G<17$ and $P=4398$--9643\,d
already pass the threshold and the mass cut (Supplement~S16; I did not run the vetting steps on them). The values below therefore describe the sensitivity of the planned search and are not constraints. Under these assumptions an empty complete
search would exclude Afb, BJ and AJlowZ overwhelmingly and A at $P(0)=3\times10^{-5}$;
the exclusion of A holds only if its normalisation is not overestimated by an order of magnitude (a tenfold lower
normalisation gives $\bar N=1.05$ and $P(0)=0.35$), whereas that of Afb survives any such revision. The normalisation is probably too high: \citet{Mapelli2026} note that it predicts 12 (A) and
186 (Afb) BHs for DR3, one to two orders of magnitude above the number found. Scaled to the two BHs of DR3, which have shorter periods, the complete search would yield about 1.8 candidates for A ($P(0)=0.17$) and 12 for Afb. With a
$10^6$-source RUWE-or-AEN prefilter the A model sits at the edge of exclusion ($\bar N=3.2$, $P(0)=0.04$, with a
range that exceeds 0.05 under the less favourable assumptions), so it is \emph{not}
excluded at 95\% confidence, while BJ ($P(0)=1\times10^{-6}$) and AJlowZ ($6\times10^{-16}$) still are at the nominal normalisation; with a tenfold lower one BJ is not ($P(0)=0.26$) and AJlowZ is marginal (0.03).
Simulated non-BH companions give no candidate (Sect.~\ref{sec:coverage}), but this bounds the impostor rate only
per system (95\% upper limit 0.2\%), so a positive count needs follow-up before comparison with the kick models.

After the release, \citet{Mapelli2026kicks} predicted 20--160 DR4 orbital solutions for unreduced and 480--2080 for
fallback-reduced kicks and, comparing them with the 26 published BHs, favour non-negligible kicks. Their count requires an orbital solution, so it is not
comparable with Table~\ref{tab:expected}; their fallback-reduced populations have most of their orbits at $P>10^4$\,d, where
that criterion loses sensitivity and partial orbits would test the same contrast.

If the noise gate had passed, every vetted $G<17$ trial would still have exceeded $\tau=68.7$ under the error rule measured on DR4
(Sect.~\ref{sec:dr4}), with its slice's median factor (all but one with the 5th-percentile factor); refitting them with the rule's errors lowers the mass limits (median
0.85) and keeps 70--90\% of the expected numbers (92--98\% at $10^6$ sources; Supplement~S13).

\begin{table*}
\centering
\caption{Expected vetted candidates in DR4, predicted for Gaussian noise (candidate $\wedge$ luminous-companion test $\wedge$
influence veto), Milky Way, $P=2700$--20\,000\,d, extinction $A_{\rm up}/1.8$; brackets give the range
described in the text. The $G<17$ cut acts on each system's apparent $G$
including extinction, through its $G$-equivalent distance. Systems with a $G$-equivalent distance beyond the 3\,kpc grid
are counted as undetectable; the extension to 15\,kpc raises the complete-search values by a factor of 1.3--1.8
and leaves the $10^6$ RUWE-or-AEN row unchanged (Supplement~S11). The DR4-run settings (MIST primary-mass
rule, 0.05\,mas parallax allowance) change these values by $-12.3$ to $-0.3\%$. The acceleration-solution
row (no download budget; DR3 acceleration step on DR4-length data) is described in Supplement~S9.
}

\label{tab:expected}
\small\setlength{\tabcolsep}{4pt}
\begin{tabular}{lrrrrr}
\toprule
Prefilter & Afb & AJlowZ & BJ & A & Chawla\\
\midrule
none (full, $G<17$) & 1100 [780--2300] & 97 [68--230] & 51 [36--110] & 10.5 [7.4--23] & 0\\
RUWE or AEN, $10^5$ & 0.09 & 0.10 & 0.004 & 0.004 & 0\\
RUWE or AEN, $10^6$ & 330 [250--570] & 35 [25--70] & 13.6 [10--24] & 3.2 [2.4--5.7] & 0\\
$G<16$, RUWE or AEN, $10^6$ & 333 & 35.8 & 13.8 & 3.2 & 0\\
p.m.\ mismatch, $10^6$, $K=1$ & 1015 & 89 & 43 & 9.3 & 0\\
p.m.\ mismatch, $10^6$, $K=10$ & 507 & 49 & 20 & 4.6 & 0\\
DR3-type acceleration solution, $G<17$ & 920 [650--2000] & 47 [33--120] & 23 [16--55] & 4.8 [3.3--11] & 0\\
\midrule
$P(0)$, RUWE or AEN $10^6$ & $\sim10^{-143}$ & $6\times10^{-16}$ & $1\times10^{-6}$ & 0.042 & --\\
\bottomrule
\end{tabular}
\end{table*}

Comparison with \citet{Nagarajan2025} is only meaningful below 4000--7000\,d and only after their
systems are passed through \emph{my} criteria ($\dchi\ge53$, $\mtwomin>3\msun$, $N_{\rm tr}\ge40$, luminous
companion test), because their ``detection'' means receiving an orbital solution. I have made this
comparison only for their isolated-binary input, the \citet{Chawla2022} population: my direct simulation of its
delayed realisations gives 1.1 candidates and no vetted candidate at 2000--5000\,d (without extinction, so upper
limits; the candidates are lost in vetting), against their $3^{+6}_{-3}$ DR4 orbital solutions for the same model. Their dynamical-channel population, on which
their fiducial forecast of $\sim30$ rests, was not available to me.

\subsection{The pre-registered DR4 run}\label{sec:plan}
\paragraph{Release-day check against DPAC orbital solutions.}
The check was to compare my limits with the DPAC \texttt{Orbital} solutions of a few hundred sources with
$P\approx1000$--2000\,d, whose orbits the DR4 baseline covers completely, and to stop the scan if my lower limit on
$a_0$ exceeded the DPAC value in more than 1\% of them or the DPAC period fell outside my accepted interval in more
than 5\%; on simulated orbits the correct pipeline passes (Supplement~S16). The check was not reached, because the
noise diagnostic stopped the run before it (Sect.~\ref{sec:dr4}). Any mandatory step of the pipeline can be overridden only with a written reason, stored with the run and
reported as a protocol deviation.

\paragraph{Planned first run.}
The release-day run was to fit $10^5$ targets with $10\le G<17$, 80\% ranked by the DR3--DR4 proper-motion
mismatch and 20\% by RUWE, with $\tau=68.7$, and 5000 fixed DR3 acceleration solutions
\citep{Halbwachs2023}. The expected yields are given in Supplement~S9; no target was fitted. Sources whose DR4 solution is
JerkColour, OrbitalPoorlyConstrained or AstroSpectroSB2 have no parallax or proper motion in
\texttt{gaia\_source} \citep{GaiaDR4KnownIssues}; they could not enter the proper-motion ranking, and the
release-day query excludes them. With DR3-type acceleration solutions in the stored trials as a proxy,
41--83\% of the vetted candidates of the $10^6$ ranking ($K=1$) and 17--69\% of the planned first run would be lost
this way; the ranking must take their proper motions from the NSS tables.

\section{Application to Gaia DR4}\label{sec:dr4}

The noise model failed its test on DR4, so under the pre-registered rule the run stopped before any target was fitted. No candidate is reported. I ran the release-day pipeline on DR4 with the archived code and decision rules,
after correcting the data access. Because its noise stage uses only the control sample, it was run early, in a separate
run with a reduced target list, once 90\% of the control sources had been downloaded (Supplement~S16).

\paragraph{Run and diagnostic.}
The RUWE-blind control sample (2700 sources) was drawn as described in
Sect.~\ref{sec:diagnostic}; epoch data were obtained for 2431 of them, and the diagnostic used a random 1000, the
archived maximum. In every slice the additive form had the larger likelihood; the scale form would have needed
factors of 1.02--1.20. The median ratios are real/twin $=1.19$ [1.10, 1.29] and real/shuffled $=1.00$ [0.94, 1.05].
The median therefore shows no correlation in time, but the noise distribution differs from the error model; the outliers themselves are
correlated within visits (see below). Both medians
(6.3 real, 5.3 twin) lie below the simulated null (14.6; Sect.~\ref{sec:lee}). At $13\le G<17$ the rule adds up to 0.25\,mas,
which the simulations did not, so the $\dchi$ of a given orbit would be a median 0.37 of that assumed in the selection
function (Supplement~S13).

\paragraph{Outliers and the stop.}
Because the median reads ``distribution'', the robust tail statistic decides between the scale form and a stop. On
each star's own MAD scale, 0.457\% of the transit residuals lie beyond $4\sigma$, against 0.024\% for the twins. The
ratio is 18.0 with a +1 count correction and 16.1 after within-visit clipping; the rule allows 3. The simulated
1\% outlier reality of Table~\ref{tab:diag} has the same raw tail fraction, 0.464\%. Clipping removes only 11\% of the tail on DR4 (Supplement~S16). The single twin set drawn in the run has unusually few outliers: over 200 new sets the ratio on DR4 is
a median 11.1 before and 9.9 after clipping (95\% range 7.2--14.1, minimum 6.3), above the limit in every set. The median test, refitted with 20 new sets, also returns
``distribution'' each time, so the stop does not depend on the draw (Supplement~S16).

With the per-slice error rule, after clipping and before any per-star error scaling, 177 of the
1000 control stars reach $\dchi\ge53$, against 0 for the twins and 126 for the shuffled data; in the simulated
reality 3\% do. Shuffling keeps each star's residual sizes. Under the rule 125 stars have $\chi^2_{\rm red}>53/14.6$
and 86 exceed 10, about half of them with RUWE $>1.4$. Most of the 177 are therefore stars whose whole data deviate
from a single-star model; the excess of 51 may reflect structure in time.
With the per-star scaling, 91 of the 615 control stars of a later test (C2, Supplement~S16) still reach 53, 78 of them with a signal that
is larger than in all ten sign-flipped copies of their own residuals. Many of these may be real binaries, so on DR4 the mass limit and the vetting, not the threshold alone, have to
reject stars without a massive companion. I measured later, on other random stars, how often they do (``False candidates'' below). Under the decision rules
(Sect.~\ref{sec:robust}) the run stops, and the comparison with DPAC orbits (Sect.~\ref{sec:plan}) and the scan were
never run. No target was fitted in this run, including the 4999 stars of the fixed DR3 acceleration list that entered the
target list; one more was drawn into the control sample.

\paragraph{Repeat with the complete download.}
I repeated the diagnostic when the full target list of the archived budget had been downloaded, with epoch data for
2684 of the 2694 control sources of that run. The verdict is again a stop. After clipping, 0.435\% of the residuals lie beyond
$4\sigma$, against 0.409\% in the first run, and over 200 new twin sets the ratio has a median of 9.5 (minimum 6.8).
The 629 stars that were not in the first diagnostic sample give 9.8 on their own (Supplement~S16).

\paragraph{What the gate does not measure.} The limit of 3 was not calibrated, and the tail ratio is not a measure of the number of false candidates: it can be higher for noise that
produces none after the veto (Sect.~\ref{sec:outliers}). Binaries in the control sample also contribute to the median ratio. The gate shows that the noise model is wrong, not how much harm this does; the tests below measure the harm.

\paragraph{Properties of the outliers.}
In all 2431 control stars
(202\,295 transits), 0.440\% of the transits lie beyond $4\sigma$.
They are spread over 514 stars and
vary between 0.23 and 0.67\% per 1-mag slice at $G=10$--18, highest at $G=11$--12 and 17--18. Removing the CCDs that deviate by
more than $4\sigma$ from their transit median (1.03\% of the CCDs) does not lower the fraction (0.484\%), so the
outliers affect whole transits; across visits they recur at the same scan angle (post hoc), as partly resolved pairs and other source structure are known to produce \citep{Holl2023scan}, and they are as frequent in stars with no orbit signal (Supplement~S16).

The DPAC flags explain them only in part: removing the
transits flagged as blended, multi-peaked or with a default colour in the image-parameter determination \citep{GaiaDR4Doc} removes 12\% of the outliers. Removing in
addition every transit with five or fewer AGIS-used CCDs, a gate or one of the two CCD-processing flags (image parameters from a reduced window; samples discarded) most frequent
among the outliers discards 37\% of all transits and about two thirds of the outliers; 0.227\% of the remaining transits are still outliers.

Stars with another DR4 source within $2''$
hold 38.8\% of the outliers, mostly in transits where the two images overlap along the scan; without these stars 0.321\% remains, and even with every neighbour star removed the real-to-twin tail ratio of the rest is 7.5 after clipping, above the limit of 3 (Supplement~S16).

Colour does not explain them either. \citet{Wu2026} find offsets of 100--230\,$\mu$as between the two fields of view for M dwarfs and very blue stars, which change during the mission. The 294 control stars with
$G_{\rm BP}-G_{\rm RP}>2$ have 0.378\% outliers (star bootstrap 95\% range 0.280--0.489\%), no more than the whole sample. Such offsets are nevertheless coherent between visits, and my tests, which pool all colours, do not exclude their effect on the limits of very red or very blue stars.

\citet{Hobbs2026} reported heavy tails at
the CCD level before DR4 in three sources of the pre-release (``a few per cent of outliers, up to 46$\sigma$'') and
fitted Student-$t$ noise with $\nu=3.0$ and 2.2 to Gaia~BH3 and HD~114762, and \citet{Liao2026}, refitting the CCD
astrometry of 3113 quasars, find that the nominal $\chi^2$ calibration fails and calibrate significance by simulation
instead. Neither measured how often such outliers occur at the transit level in a random sample of
stars. With a different detector, \citet{Nasution2026} finds that thresholds calibrated on simulated noise flag 12.0\% of 577
DR4 quasars with $G<16$, which cannot have companions, against 0.89\% in the simulation; scan-angle filters like those of the DR4 exoplanet pipeline
reduce this to 3.1\%. AGIS downweights deviant CCD observations by design (\citealt{Lindegren2012}, Eq.~66) and, for the DR4
parameters, rejects those beyond 4.83 times their uncertainty including the source excess noise, on average 0.6--1.0\% of the along-scan CCD observations at $G\le18$
\citep[Sect.~3.6.2 and Table~10]{Hernandez2026astro}. The outliers here come in addition: I use only the CCDs it kept, and a shift of a whole transit by $4\sigma$ is only $4/\sqrt8\,\sigma$ per CCD.
A five-parameter Gaussian fit of the same transits still reproduces the catalogue parallaxes (Supplement~S16), but
an orbit search over thousands of shapes can fit one deviant transit with a periastron spike (Sect.~\ref{sec:outliers}).

\paragraph{A deviation that was tested and rejected.}
Because clipping leaves most outliers, I tested one deviation from the archived protocol: continuing with the
larger of 68.7 and an empirical threshold from the sign-flip null of Sect.~\ref{sec:lee}, which keeps every
transit's residual. Its acceptance criteria were fixed in advance in a dated log that is not externally registered.
The first attempt exposed a defect of the archived sign-flip stage, which I corrected. The second and third attempts
failed their criteria, and the two null samples gave thresholds of 198.7 and 115.1. The deviation was therefore
rejected under its own rule (Supplement~S16).

\paragraph{False candidates in random stars.}
After the run I measured how many random stars the candidate rules let through. The sample has 2399 stars with $10\le G<16$ from
120 random sky patches, outside the target list and the control sample, and 257 quasars, which cannot have companions. A random star is not expected to
have a black-hole companion, so every candidate here counts as false. The fits were made for a separate search and differ slightly from the archived pipeline (Supplement~S16).

With the archived candidate definition ($\dchi\ge68.7$, limit above $3\msun$, at least 40 transits), 352 random stars pass the threshold, 30 of them also pass the
mass cut, and 9 (0.38\%) remain after the influence veto and the luminous-companion test. The archived protocol uses the larger of 68.7 and the sign-flip threshold. The archived
sign-flip stage had a defect, but at the two thresholds that the corrected stage gave, 115.1 and 198.7, 4 stars and 1 star remain. At these rates a run of $10^5$ random stars
would list about 40 to 400 false candidates (95\% intervals 1--230 and 170--710); for targets chosen for anomalous astrometry the number could be higher. The archived rules alone were therefore not safe on DR4. Whether the run would have reported spurious candidates without the noise gate
is not known: other mandatory steps followed, such as the sign-flip stage, whose archived version would have failed (Supplement~S16), and the refits that this count leaves out.

\begin{figure*}
\centering
\includegraphics[width=\textwidth]{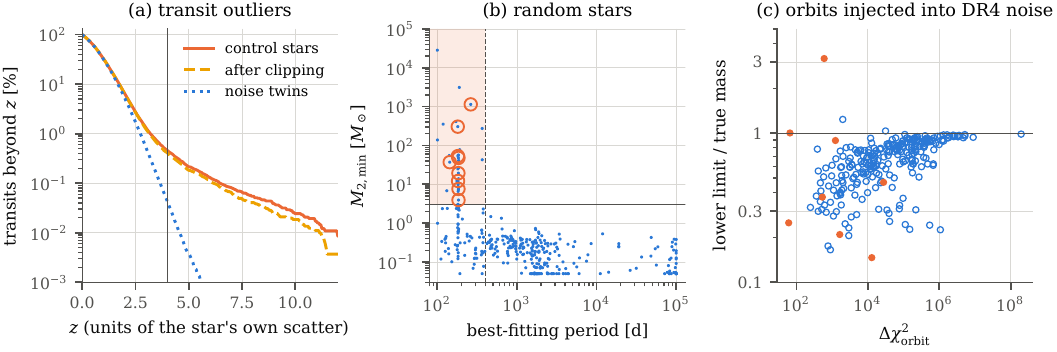}
\caption{The method on real DR4 epoch data. (a) Fraction of transits whose residual from the five-parameter fit exceeds $z$ times the star's own scatter (MAD scale), for the 1000 control
stars of the diagnostic, before and after within-visit clipping, and for their noise twins (20 sets). (b) Lower limit against best-fitting period for the random stars with
$\dchi\ge68.7$. Shaded: $\mtwomin>3\msun$ with a best period below 400\,d, which the stricter rules remove; circled: the 9 stars that also pass the influence veto and the luminous-companion test.
The limits below $2.4\msun$ are mostly those before the per-star error scaling, which can only lower them.
(c) Ratio of the limit to the true mass for the 263 injected orbits with $\mtwomin>3\msun$ in real DR4 noise (no parallax allowance); filled: best fit at the
eccentricity edge ($e\ge0.94$). Points above the line are failures of the limit.}
\label{fig:dr4}
\end{figure*}

All 30 stars have best-fitting periods below 400\,d, and 22 lie at the
eccentricity edge of the grid, the signature of a spurious fit (Sect.~\ref{sec:outliers}). For 21 of them the period is 170--195\,d (Fig.~\ref{fig:dr4}b), close to half a year, one of the
periods at which signals that depend on the scan angle produce spurious orbits \citep{Holl2023scan}. \citet{Tenachi2026} likewise reject DR4 orbits at scanning-law
periods unless a second data set confirms them.

Stricter rules remove them. They were tuned on the control sample above and on the exploration set of the separate search, a random 10\% of the target list that was fitted after the run described here
(Supplement~S16). They were fixed before the new stars were drawn and require $\dchi\ge100$ and a best-fitting period above
400\,d. Of the 224 random stars that pass both cuts, none has a limit above $3\msun$ (0 of 2399; 95\% upper limit 0.12\%), and no quasar reaches even $\dchi=53$ (0 of 257;
1.2\%). The period cut does the work: without it, 20 stars with $\dchi\ge100$ have a limit above $3\msun$; without the higher threshold, none does. The rules cost little
at the periods studied here. None of the 8327 vetted $G<17$ trials of the selection function is lost, so these two cuts do not change the expected numbers of Table~\ref{tab:expected}. The third rule of Table~\ref{tab:dr4rules}, no DR4 source within $2''$, would:
the simulated stars have no neighbours, whereas 17.6\% of the control stars have one.
These rules were not archived before DR4. Targets chosen for anomalous astrometry may also give more false candidates than random stars, so the test shows
that a cleaner search is possible, not that its false-candidate rate is known. Table~\ref{tab:dr4rules} compares the two sets of rules.

\paragraph{A separate search with stricter rules.}
After these tests I searched the remaining 90\% of the target list in a separate analysis, with the lists, rules and code archived before its fits (doi:10.5281/zenodo.25808232).
It does not replace the pre-registered run, whose verdict stands, and its noise model is no better; false candidates are removed by cuts. The rules are the stricter ones of Table~\ref{tab:dr4rules}, with further cuts on fits at the
eccentricity edge ($e\ge0.94$), on signals that follow harmonics of the scan angle, and on the limit under a Student-$t$ likelihood. The primary list holds 76\,411 stars with a DR3--DR4 proper-motion change or a DR3 acceleration.
Of these, 311 have $\dchi\ge100$, a best-fitting period above 400\,d and a limit above $3\msun$; 288 of the 311 lie at the eccentricity edge. One star passes every cut. It is Gaia~BH26, already published by DPAC,
with a limit of $7.9\msun$ against the DPAC mass of $8.1\msun$. I matched the result with the DPAC table only after the search, but BH26 is one of the 24 systems of the comparison below, so it is a recovery and not a blind discovery.
No other star of this list passes (95\% upper limit on the rate 0.004\%), and none of 683 further stars with a DR4 acceleration solution does.
A secondary list of 17\,445 stars chosen by RUWE, from which the protocol allows no candidate to be claimed, leaves one star that is not in the DPAC table. I do not regard it as a black-hole candidate: half of its images are double-peaked
(\texttt{ipd\_frac\_multi\_peak} $=50$), and the residuals of the orbit fit are 335 times the reported errors, so its limit is not reliable. A cut on the image shape, which these rules lack, would remove it.
The rules of Table~\ref{tab:dr4rules} alone would not have been enough for such targets: before the neighbour test they leave 55 stars, 49 of them at the eccentricity edge.
The absence of new candidates says little about the population. In simulations the full set of cuts, without the neighbour test, recovers 38\% (34--43\%) of black holes with $P=500$--20\,000\,d, and 7\% (5--10\%)
once the proper-motion selection is included (Supplement~S16 describes the simulation); at 5000--20\,000\,d both fractions are 3\%. Only 2 of the 126 DPAC candidates are in the list, and none of the four systems of \citet{ElBadry2026long} with $G<17$ is in any list of the separate search, although all four pass the threshold and the mass cut when they are fitted (below). The target selection, not only the cuts, therefore misses known systems at these periods.

\paragraph{Coverage in real DR4 noise.}
The coverage of Sect.~\ref{sec:coverage} was measured with Gaussian noise. As a test with the outliers of DR4, I added 480 simulated dark-companion orbits
($M_2=5$--$30\msun$, $P=500$--$20\,000$\,d, $e<0.9$) to the residuals of randomly chosen control stars ($10\le G<17$, $\varpi/\sigma_\varpi>5$, no DR4 source within $2''$).
The residuals of each visit first received a common random sign, which removes any orbit of the star itself but keeps its outliers and their clustering within visits
(Supplement~S16). Of the 461 detected orbits ($\dchi\ge53$), the limit exceeds the true mass in 4 (0.9\%; 95\% interval 0.2--2.2\%). Among the 263 with a limit above $3\msun$ this is
4 of 263 (1.5\%; 0.4--3.8\%), and 3 of 100 (3.0\%; 0.6--8.5\%) for $P\ge2000$\,d. These numbers are for no parallax allowance; with an allowance of 0.08\,mas, 1 of 227 exceeds. The 0.05\,mas
of the archived run lies between the two (Supplement~S16). The stricter rules remove false candidates but do not improve this rate: three of the four remain.
The rate for all candidates is below the nominal 5\%, but most of them are strong signals (median $\dchi\approx37\,000$). Of the 23 candidates with $\dchi<1000$ the limit exceeds the true mass in 2 (8.7\%; 1.1--28\%), so for weak signals, and for
$P\ge2000$\,d, this test is too small to show that the nominal rate holds. A single failure can still be large: in one system
the limit is 3.2 times the true mass (42.7 against $13.5\msun$), with the best fit at the eccentricity edge of the grid (Fig.~\ref{fig:dr4}c). A limit whose best-fitting orbit
lies at that edge should not be used without a second data set. The stored trials of the selection function, which have Gaussian noise, agree: with the MIST rule the limit exceeds the true mass in 35 of 641 candidates with a best-fitting $e\ge0.94$ (5.5\%)
and in 159 of 9505 others (1.7\%); for $\dchi<1000$ the counts are 21 of 171 (12\%) and 17 of 355 (4.8\%). A cut at $e\ge0.94$ would remove 4.7\% of the 8327 vetted $G<17$ trials, and 15\% of those with a true $e\ge0.8$. I made this comparison after the DR4 tests. The real-noise test does not cover stars with close neighbours or errors that are coherent between visits; the random signs also remove errors that repeat at the same scan angle, which the outliers do, so real noise may be harder than this.

\begin{table}
\centering
\caption{Candidate rules archived before DR4 and the stricter rules suggested by the tests on DR4. Both also require at least 40 transits, $\mtwomin>3\msun$, the influence veto and
the luminous-companion test. The stricter rules are a result of this paper, not part of the pre-registered protocol.}
\label{tab:dr4rules}
\setlength{\tabcolsep}{3pt}
\begin{tabular}{lcc}
\toprule
 & archived & stricter\\
\midrule
threshold on $\dchi$ & 68.7$^{a}$ & 100\\
best-fitting period & no cut & $>400$\,d\\
DR4 source within $2''$ & no cut & excluded$^{b}$\\
\midrule
false candidates, 2399 random stars & 9$^{a}$ & 0\\
quasars with $\mtwomin>3\msun$, of 257 & 0 & 0\\
vetted simulated candidates kept, of 8327 & 8327 & 8327$^{b}$\\
\bottomrule
\end{tabular}

\smallskip
\parbox{\linewidth}{\footnotesize $^{a}$ Or the sign-flip threshold if larger: 4 false candidates at 115.1 and 1 at 198.7. $^{b}$ Unless the neighbour is modelled (Gaia~BH42, below); not applied
in the counts of this table.}
\end{table}

\paragraph{The DPAC black holes.}
Separately from the run, and with no part in its decision, I fitted the DR4 epoch astrometry of the black holes
published by DPAC \citep{GaiaMazeh2026}, as a check against the DPAC orbital solutions. The DPAC black-hole table lists 126 candidates, including uncertain and refuted ones;
12 have $P\ge2000$\,d, the longest is Gaia~BH3 at 4400\,d, and none has $P>5000$\,d. Of the 26 named candidates
(Gaia~BH1--BH26), 24 have $P\ge100$\,d. All 24 exceed $\dchi=68.7$ with each of three error choices (reported errors,
$+0.04$\,mas, and errors scaled by the within-transit $\chi^2_{\rm red}$ where it exceeds one).

With the full error chain of the run (per-slice rule, within-visit clip, per-star scale) all 24 still exceed it (smallest $\dchi=236$),
and the limits fall by a median factor of 0.86 (Supplement~S16). With
$M_{1,\rm low}=0.61$ times the DPAC primary mass (the $e^{-2\sigma}$ rule with $\sigma_{\ln M_1}=0.25$, as in the selection function), for none does
the 95\% lower limit, taken as the smallest of the three, exceed the DPAC companion mass; for Gaia~BH3 it is
$\mtwomin=29.9\msun$, against the DPAC value of 31.1\msun. The mass-function bound, which does not use $M_1$, exceeds the DPAC value for two of the 24, both with solutions
that add radial velocities (Supplement~S16).

All 24 are strong detections,
and only 5 of the 24 have periods longer than the 66-month baseline, so the check compares the limit with the DPAC masses but does not test its coverage for
partial orbits near the threshold. \citet{Wen2026} likewise find masses consistent with the published ones for
Gaia~BH1--3 from joint fits of DR4 epoch astrometry and radial velocities.

\paragraph{Scope of the result.}
The stopped run says nothing about the black-hole population or the kick prescriptions of
Sect.~\ref{sec:expected}. Using the method on DR4 needs at least the stricter rules of Table~\ref{tab:dr4rules} and the cut at the eccentricity edge ($e\ge0.94$) of the separate search. The rules of the table remove the false candidates seen in random stars, but not their cause; stars with anomalous astrometry
need the further cuts of the separate search, and even its one surviving star would need independent velocities if it were not already published. The rules also
give up best-fitting periods below 400\,d. A noise model that allows for the outliers, such as the Student-$t$ likelihood of
\citet{Hobbs2026} or a mixture, with a term for errors common to a visit, and a threshold calibration that does not extrapolate the tail, are left to future work.
The gate also stops the simulated 1\% outlier reality of Table~\ref{tab:diag}, whose spurious detections the later influence veto removes, so a
stop does not by itself prove that false candidates would have followed. On DR4 the random stars above suggest it, as far as the steps that were counted go.

Nor does the stop mean that DR4 cannot be searched with a Gaussian likelihood. \citet{ElBadry2026long} scale the transit
errors by a factor calibrated on single stars as a function of magnitude and colour, reject up to three transits beyond
$4\sigma$ from the orbit fit and require the mass function to stay large without the most influential visits;
\citet{Mouzykantskii2026} add a calibrated error floor, clip once at $5\sigma$, and find no false candidate in 117\,500 noise
trials (95\% upper limit $2.5\times10^{-5}$ per star). My influence veto resembles the visit test, but it acts after the
noise gate, and my archived rule does not clip against the orbit fit. \citet{ElBadry2026open} calibrate the epoch errors empirically and
fit 4.1 million orbits. The stop applies only to the error model and threshold used here.

After these results were known, and outside the pre-registered run, I applied the limit to the 12 systems of
\citet{ElBadry2026long}, with the \textit{Gaia} data alone, their primary masses and the three error choices used above for the DPAC black holes.
All 12 exceed $\dchi=68.7$, and the limit exceeds $3\msun$ for eight (Supplement~S16 lists them); the six quoted in Sect.~\ref{sec:intro} refer to $3\sigma$ limits. For 11 systems it lies below the published median
companion mass from the joint fit with archival data. For BH42 ($G=17.06$) it does not: the limit is $30.3\msun$, the published median $17.2\msun$.
The probable cause is a neighbour $0.35''$ away, which shifts the measured position of this star by an amount that depends on scan angle; \citet{ElBadry2026long} model
this shift and my fit does not. My resolved-pair test (Supplement~S14) does not flag the star. A search of the DR4 catalogue within $2''$ does, and flags none of
the other 11. How far the limit is wrong for BH42 is not settled. \citet{Shahaf2026BH42} fit the \textit{Gaia} data without the transits in which the two images nearly overlap. Their best mass function is $32\msun$, and their $2\sigma$ lower limit on the black-hole mass is $18\msun$, far below mine.
The limit should therefore not be used for a star with a DR4 source within $2''$ (17.6\% of the control stars) unless the
neighbour is modelled; the archived rules have no such step. The 12 systems were published because they require massive companions, so this comparison measures neither
coverage nor completeness.

\paragraph{Using a limit for follow-up.}
The best-fitting period of a partial orbit is not an ephemeris: for five of these 12 systems it is 77\,000--100\,000\,d, against
published periods of 2250--9643\,d. An observer should use the range of accepted periods instead. For the systems of the selection function
with $P=2700$--20\,000\,d the visible star has a semi-amplitude of 9--41\,km\,s$^{-1}$ at the mean inclination (circular orbits; Supplement~S13), so its velocity changes by
at most $2\pi K/P\approx1$--35\,km\,s$^{-1}$ per year. The first spectra should confirm the primary mass and show a single set of lines;
velocities over a few years then test the predicted trend.

\section{Discussion}\label{sec:discussion}

\paragraph{Coverage and certificate.}
``Conservative'' means that the limit has at least its nominal coverage provided that (a) the true primary
mass lies in the assumed range, (b) the companion is dark, (c) the noise model holds and no close neighbour
disturbs the positions (Sect.~\ref{sec:dr4}), (d) the parallax is not biased low by more than the allowance, and (e) the signal is not weak: among candidates with $\dchi<1000$ the limit fails in 7.2\% of the simulated cases (Sect.~\ref{sec:coverage}).
With the median DR4 parallax bias of $-46\,\mu$as and the allowance of 0.05\,mas, 1.6--1.7\% of the simulated candidates fail; with the largest estimated bias, $-80\,\mu$as, 9--10\%; and with the median bias and no allowance, 19--20\%
(Supplement~S13). A search of DR4 should therefore correct each star's parallax with the catalogue's own estimate. In real DR4 noise, where (c) is violated by the outliers, the limit exceeded the true mass in 4 of 263 injected candidates. ``95\% limit'' means the nominal $\Delta=2.71$ acceptance region; the primary-mass
step has no probability content of its own, and the measured coverage (Sect.~\ref{sec:coverage}) is $\approx99\%$
overall and at least 97.9\% in every period, distance, companion-mass and primary-type bin for detected trials
(98.3\% for $G<17$; 97.85\% over all $G$ with metal-poor primaries; Supplement~S12) when the true $M_1$ lies in
the assumed range. Among candidates it is 98.1\% overall and 95.9\% for $0.8\msun$ dwarfs; for vetted candidates of a $G<17$ search weighted by the Mapelli populations it is 97.1--98.7\% (measured with the $e^{-2\sigma}$ rule).
The bound on $a_0$ is proven for each examined shape (period, eccentricity, periastron time): the Frank--Wolfe duality gap shows that no
Thiele--Innes vector in the confidence ellipsoid has a smaller $a_0$. The coverage of the mass limit is not proven; I measured it by simulation.
It would be guaranteed if the true shape, Thiele--Innes constants and parallax
lay inside the projection of the joint $\Delta\chi^2\le2.71$ region onto these eight coordinates, but
asymptotically that holds in only $\approx5\%$ of cases
($P(\chi^2_8\le2.71)=0.049$); the coverage comes instead from
the profile of $M_2$ over the whole accepted region, which can contain a smaller mass even when it misses the
truth. The completeness of the grid search is likewise tested, not proven
(checked by brute force on 200 systems, with eight limits 0.3--5.8\% too high; Sect.~\ref{sec:bruteforce}). Orbits outside the searched range and short-period aliases are discussed in Supplement~S13.

\paragraph{Noise model.}
The thresholds (53 for the selection function; 68.7 for a prefiltered or complete $G<17$ DR4 run) rest on simulated Gaussian noise,
to be cross-checked by the mandatory sign-flip null at the level the control sample resolves. On DR4 that null gave thresholds of 115.1 and 198.7 from two samples, so it did not confirm them, and the noise
validation required before any candidate is reported (Sect.~\ref{sec:robust}) stopped the run (Sect.~\ref{sec:dr4}). The independent null tests the threshold only to a
per-star rate of order $10^{-3}$, not $10^{-6}$; the $10^{-6}$ level remains a tail-model extrapolation. Its one
exceedance also shows how quickly the tail thickens when the error rule is inadequate: the star at
$\dchi=54.3$ with the per-slice rule gives 18.3 with its true noise. Extreme-value methods on a larger null set would replace the extrapolation by a measurement, but a 95\% upper
limit of $10^{-6}$ with no exceedance needs $\approx3\times10^6$ null stars, several weeks of full fits on one
machine; the $\sim5$ million systems of the \citet{Yahalomi2026} catalogue would suffice.

\paragraph{Prefilter.}
The low completeness of RUWE-based preselection at budgets of order $10^6$ sources (it reaches 50\% only at
$\sim3$--$4\times10^6$; Sect.~\ref{sec:prefilter}) is the main limitation on the data side; what stopped the DR4 run was the noise model, which more data do not repair. With bulk access to $\sim10^7$ sources it largely disappears. The DR3--DR4 proper-motion
mismatch is the most promising alternative, but its contamination must be measured on the real
catalogues, and in DR4 it must include accelerating sources through their NSS proper motions (Sect.~\ref{sec:plan}). Any prefilter enters the selection function explicitly. An untested extension is a scan-angle-aware periodicity test such as the periodogram of \citet{Binnenfeld2026}, which on the DR4
pre-release suppresses a recurrent $\sim54$\,d scan feature, as an inexpensive veto before the full fit.

\paragraph{Further limitations.}
I compared the limit with a posterior percentile only for Gaia~BH3 and three simulated systems (Supplement~S6), so I do not know which of the two is tighter at equal coverage; that needs both methods on the same injections. Supplement~S13 discusses which simulation assumptions have been checked against real data, the per-star error scaling, dust maps, the parallax zero point, luminous companions and higher multiplicity, and scan-law resonances.

\section{Conclusions}\label{sec:conclusions}
\begin{enumerate}
\item A profile likelihood over $(P,e,T_p)$ with a Frank--Wolfe duality-gap certificate for $\min a_0$
gives a lower limit on a dark companion's mass. Of 200 systems checked by brute force, 192 have a limit no higher than
the brute-force value to within 0.1\%; in eight it is 0.3--5.8\% too high, because the minimum is certified for each orbital shape examined but the search over shapes, limited to $e\le0.95$, is numerical.
\item The look-elsewhere effect makes $\Delta\chi^2=2.71$ limits meaningless without a detection
threshold. Under Gaussian noise $\dchi\ge53$ corresponds to $\sim10^{-6}$ false detections per star. This is a tail-model extrapolation; the simulations themselves, with no false detection in
61\,500 stars, show only a rate below $4.9\times10^{-5}$. The threshold
leaves a limit above the true mass for 1.9\% of the simulated candidates (4.1\% for $0.8\msun$ dwarfs; 7.2\% for candidates with $\dchi<1000$), including 5 of the 17 candidates at $\dchi=53$--100, if the parallax is unbiased. With the largest estimated DR4 parallax bias
and the allowance of the run, this rate is 9--10\% for all candidates. Each limit should therefore be quoted with its $\dchi$ and the failure rate measured at that strength, and a weak candidate is a target for follow-up, not a 95\% statement. A
candidate is a star whose data require a dark companion above $3\msun$, not a confirmed black hole.
\item The threshold is sensitive to the error scale, outliers and correlated noise. A paired diagnostic, a per-star
error scaling and a two-layer outlier protection handle these in simulations, with decision rules fixed before DR4. On DR4 they were not sufficient: clipping removes 11\% of the outlier tail,
and false candidates remain after all layers.
\item On real \textit{Gaia} epoch data of BH3 (44\% of the orbit) the method gives $M_2>30.8\msun$
(published $32.7\pm0.8$, in DR4 $31.1\pm0.6$; $28.8\msun$ with the settings of the DR4 run), while the DR3-length subset gives $0.44\msun$.
\item The limit requires that no close neighbour disturbs the positions. Of 12 published long-period DR4 systems it exceeds the published median mass for one,
Gaia~BH42 ($30.3$ against $17.2\msun$), which has a neighbour $0.35''$ away and whose mass is still debated. Stars with a DR4 source within $2''$ should be left out unless the neighbour is modelled.
\item At realistic download budgets, ranking by RUWE recovers only 5--9\% of the systems the full fit recognises
in a sample uniform in volume at 1--3\,kpc, and 27--36\% in the population models ($\sim20\%$ when they extend to 15\,kpc);
downloading the data takes longer than fitting them.
\item For a $10\msun$ BH at 1\,kpc, DR4-length data give a limit above $3\msun$ in all trials up to 2714\,d, in 10\% at 7368\,d and in none at 12\,139\,d and beyond. The gain over DR3 therefore lies mainly at 2000--5000\,d.
\item Folded through the \citet{Mapelli2026} populations, a complete $G<17$ search at $P=2700$--20\,000\,d would
yield, at the simulated noise level, $\sim10$ vetted candidates within 3\,kpc for unreduced kicks and $\sim10^3$ for fallback-reduced kicks,
conditional on a population normalisation known at best to an order of magnitude. These are predictions for Gaussian noise, not results.
\item On DR4 the archived noise diagnostic stopped the run before any target was fitted: transit outliers beyond
$4\sigma$ of the star's own scatter are about 11 times more frequent than in the noise twins, and 10 times after clipping (18 and 16 in the single draw of the
run). A repeat with the complete download stopped again. A deviation to
an empirical sign-flip threshold failed its control tests, so no candidate is reported. 
\item In 2399 other random stars the archived rules leave 9 false candidates at the simulated threshold, and 4 and 1 at the two sign-flip thresholds; most have a
best-fitting period near half a year. Stricter rules, fixed before these stars were drawn ($\dchi\ge100$ and a best period above 400\,d), leave none and lose none of the vetted
candidates of the selection function. For orbits injected into real DR4 residuals, with signs randomised by visit, the limit exceeds the true mass in 4 of 263 candidates (3 of 100 at $P\ge2000$\,d), once by a factor of 3.2. For weak signals this test is too small, and it removes errors that repeat between visits, so it does not show that the coverage holds in the full DR4 noise.
\item A separate search of 76\,411 of the targets, with stricter rules archived before its fits, recovers the published Gaia~BH26 and finds no new candidate. In a secondary list, from which no candidate could be claimed, one more star passes; its image is double-peaked and its limit is not reliable. The cuts keep only 7\% of simulated
black holes once the target selection is included (3\% at 5000--20\,000\,d), so this does not constrain the population.
\end{enumerate}

The bound on $a_0$ for a given orbital shape applies to any least-squares fit of epoch astrometry with linear Thiele--Innes constants, and the
transit-level outlier rate of DR4 (0.440\% beyond $4\sigma$ in a random control sample) matters for any Gaussian-likelihood fit of these data. On the DPAC
black holes, with the conservative primary mass, the limit stays below the published masses (its mass function exceeds
the DPAC value for 2 of 24).

\section*{Data and code availability}
Details referred to as Supplement~S1--S16 are in the supplementary material,
archived together with the code. The \gaiabh{} package, the analysis scripts and the saved results behind the simulations and the pre-release tests
are archived at Zenodo (doi:\zenodoDOI), frozen before the DR4 release; the results on DR4 and the checks added later belong to the version archived with this paper (doi:\zenodoDOIvtwo). The release-day pipeline, with a run
configuration fixing every threshold, is part of the frozen version. The DR4 run used this version with the
corrections listed in Supplement~S16; the corrected code and the scripts of the control tests are in
the version archived with this paper. For the DR4 run I publish the files
the pipeline wrote before it stopped (the RUWE-blind control source list and the noise-diagnostic result with the
per-slice error-rule parameters), the transit-level outlier features of the control stars with their image-parameter statistics, and the dated acceptance
criteria and results of the control tests of the deviation. The archive includes a pinned dependency list
(JAX 0.12.0.1, NumPy 2.5.4, SciPy 1.18.1, Python 3.12). Simulations use fixed
seeds, so the tables can be regenerated in the order given in the repository README, which also lists the source
of every figure, table and quoted number.
The use of generative AI is described in Sect.~\ref{sec:ai} and in the Acknowledgments. The test suite (599 passing tests
at the time of writing) covers the Kepler solver, the certified $a_0$ bound, the noise diagnostic,
the outlier rules, the DR4 reader and the release-day pipeline. The v2 selection function is
released as a table (CSV and FITS, 320 cells, with per-eccentricity-band trial counts and
binomial intervals) and through a function \texttt{detection\_probability}$(P,M_2,d,M_G)$ that reproduces the
3\,kpc numbers of Table~\ref{tab:expected}; the additional distant cells are
released as a separate table, so that other population models can be folded through it. The BH3
 epoch astrometry (\copyright~ESA 2024) was obtained through the
\texttt{gaiamock} repository; the DR4 pre-release, GOST scan predictions, dust maps and population
catalogues are publicly available from the sources cited, and the mock epoch astrometry of \citet{Yahalomi2026}
from Zenodo (doi:10.5281/zenodo.23789041, CC~BY~4.0).

\textit{Software:} \texttt{JAX} \citep{jax2018}, \texttt{dynesty} \citep{Speagle2020}, \texttt{gaiamock} \citep{ElBadry2024gaiamock}, Astropy \citep{Astropy2022}, astroquery \citep{Ginsburg2019}, astropy-healpix, h5py, NumPy \citep{Harris2020}, SciPy \citep{Virtanen2020}, Matplotlib \citep{Hunter2007}.

\section*{Acknowledgments}
This work has made use of data from the European Space Agency (ESA) mission \textit{Gaia}
(\url{https://www.cosmos.esa.int/gaia}), processed by the \textit{Gaia} Data Processing and Analysis
Consortium (DPAC, \url{https://www.cosmos.esa.int/web/gaia/dpac/consortium}). Funding for the DPAC
has been provided by national institutions, in particular the institutions participating in the
\textit{Gaia} Multilateral Agreement. I thank K.~El-Badry and collaborators for making
\texttt{gaiamock}, its GOST scan grid and noise tables public; G.~Green and collaborators for
Bayestar19; J.-L.~Vergely, R.~Lallement and N.~Cox for their 3D extinction cubes; M.~Mapelli and
collaborators and C.~Chawla and collaborators for publishing their population catalogues on Zenodo;
and E.~Mamajek for maintaining the main-sequence table.
\textit{AI disclosure.} Generative AI (Anthropic's Claude Opus 5.5 and 5.6, Sonnet 5.5 and Fable 5.2, used through Claude Code) was used extensively
for the analysis code, the simulations and the preparation of the text. Every result in the paper is
produced by the scripts in the repository; the main numbers are checked automatically against their source logs. I read the full text, reviewed the
methods and results, and went through the references. Most of the code was checked by tests and not line by line. I take full responsibility for the content.

\bibliographystyle{aasjournal}
\bibliography{refs}

\begin{thebibliography}{}
\expandafter\ifx\csname natexlab\endcsname\relax\def\natexlab#1{#1}\fi
\providecommand{\url}[1]{\href{#1}{#1}}
\providecommand{\dodoi}[1]{doi:~\href{http://doi.org/#1}{\nolinkurl{#1}}}
\providecommand{\doeprint}[1]{\href{http://ascl.net/#1}{\nolinkurl{http://ascl.net/#1}}}
\providecommand{\doarXiv}[1]{\href{https://arxiv.org/abs/#1}{\nolinkurl{https://arxiv.org/abs/#1}}}

\bibitem[{Andrews {et~al.}(2019)Andrews, Breivik, \& Chatterjee}]{Andrews2019}
Andrews, J.~J., Breivik, K., \& Chatterjee, S. 2019, ApJ, 886, 68,
  \dodoi{10.3847/1538-4357/ab441f}

\bibitem[{Andrews {et~al.}(2023)Andrews, Breivik, Chawla, Rodriguez, \&
  Chatterjee}]{Andrews2023}
Andrews, J.~J., Breivik, K., Chawla, C., Rodriguez, C.~L., \& Chatterjee, S.
  2023, ApJ, 946, 111, \dodoi{10.3847/1538-4357/acbb5f}

\bibitem[{Andrews {et~al.}(2022)Andrews, Taggart, \& Foley}]{Andrews2022}
Andrews, J.~J., Taggart, K., \& Foley, R. 2022, arXiv e-prints,
  arXiv:2207.00680

\bibitem[{Arenou {et~al.}(2026)}]{Arenou2026}
Arenou, F., {et~al.} 2026, arXiv e-prints, arXiv:2612.04623

\bibitem[{{Astropy Collaboration} {et~al.}(2022){Astropy Collaboration},
  Price-Whelan, Lim, {et~al.}}]{Astropy2022}
{Astropy Collaboration}, Price-Whelan, A.~M., Lim, P.~L., {et~al.} 2022, ApJ,
  935, 167, \dodoi{10.3847/1538-4357/ac7c74}

\bibitem[{Baycroft {et~al.}(2026)Baycroft, Faria, \& Delisle}]{Baycroft2026}
Baycroft, T.~A., Faria, J.~P., \& Delisle, J.-B. 2026, A\&A, 714, A288,
  \dodoi{10.1051/0004-6361/202661563}

\bibitem[{Bell \& McCaffrey(2002)}]{BellMcCaffrey2002}
Bell, R.~M., \& McCaffrey, D.~F. 2002, Survey Methodology, 28, 169

\bibitem[{Binnenfeld {et~al.}(2026)Binnenfeld, Shahaf, Anderson, Rix, \&
  Zucker}]{Binnenfeld2026}
Binnenfeld, A., Shahaf, S., Anderson, R.~I., Rix, H.-W., \& Zucker, S. 2026,
  A\&A, 715, A330, \dodoi{10.1051/0004-6361/202661484}

\bibitem[{Blunt {et~al.}(2017)Blunt, Nielsen, De~Rosa, {et~al.}}]{Blunt2017}
Blunt, S., Nielsen, E.~L., De~Rosa, R.~J., {et~al.} 2017, AJ, 153, 229,
  \dodoi{10.3847/1538-3881/aa6930}

\bibitem[{Bradbury {et~al.}(2018)Bradbury, Frostig, Hawkins,
  {et~al.}}]{jax2018}
Bradbury, J., Frostig, R., Hawkins, P., {et~al.} 2018, {JAX}: composable
  transformations of {Python+NumPy} programs,
  \url{http://github.com/jax-ml/jax}

\bibitem[{Brandt(2021)}]{Brandt2021}
Brandt, T.~D. 2021, ApJS, 254, 42, \dodoi{10.3847/1538-4365/abf93c}

\bibitem[{Breivik {et~al.}(2017)Breivik, Chatterjee, \& Larson}]{Breivik2017}
Breivik, K., Chatterjee, S., \& Larson, S.~L. 2017, ApJL, 850, L13,
  \dodoi{10.3847/2041-8213/aa97d5}

\bibitem[{Cameron {et~al.}(2008)Cameron, Gelbach, \& Miller}]{Cameron2008}
Cameron, A.~C., Gelbach, J.~B., \& Miller, D.~L. 2008, Review of Economics and
  Statistics, 90, 414, \dodoi{10.1162/rest.90.3.414}

\bibitem[{Chawla {et~al.}(2026)Chawla, Chatterjee, \& Breivik}]{Chawla2025}
Chawla, C., Chatterjee, S., \& Breivik, K. 2026, ApJ, 1007, 170,
  \dodoi{10.3847/1538-4357/ae8c3c}

\bibitem[{Chawla {et~al.}(2022)Chawla, Chatterjee, Breivik, Moorthy, Andrews,
  \& Sanderson}]{Chawla2022}
Chawla, C., Chatterjee, S., Breivik, K., {et~al.} 2022, ApJ, 931, 107,
  \dodoi{10.3847/1538-4357/ac60a5}

\bibitem[{Choi {et~al.}(2016)Choi, Dotter, Conroy, Cantiello, Paxton, \&
  Johnson}]{Choi2016}
Choi, J., Dotter, A., Conroy, C., {et~al.} 2016, ApJ, 823, 102,
  \dodoi{10.3847/0004-637X/823/2/102}

\bibitem[{Delchambre {et~al.}(2023)Delchambre, Bailer-Jones, Bellas-Velidis,
  {et~al.}}]{Delchambre2023}
Delchambre, L., Bailer-Jones, C. A.~L., Bellas-Velidis, I., {et~al.} 2023,
  A\&A, 674, A31, \dodoi{10.1051/0004-6361/202243423}

\bibitem[{Delisle \& S{\'e}gransan(2022)}]{DelisleSegransan2022}
Delisle, J.-B., \& S{\'e}gransan, D. 2022, A\&A, 667, A172,
  \dodoi{10.1051/0004-6361/202244018}

\bibitem[{Di~Carlo {et~al.}(2024)Di~Carlo, Agrawal, Rodriguez, \&
  Breivik}]{DiCarlo2024}
Di~Carlo, U.~N., Agrawal, P., Rodriguez, C.~L., \& Breivik, K. 2024, ApJ, 965,
  22, \dodoi{10.3847/1538-4357/ad2f2c}

\bibitem[{Dotter(2016)}]{Dotter2016}
Dotter, A. 2016, ApJS, 222, 8, \dodoi{10.3847/0067-0049/222/1/8}

\bibitem[{El-Badry(2025)}]{ElBadry2025}
El-Badry, K. 2025, OJAp, 8, \dodoi{10.33232/001c.138448}

\bibitem[{{El-Badry} {et~al.}(2024{\natexlab{a}}){El-Badry}, Lam, Holl,
  Halbwachs, Rix, Mazeh, \& Shahaf}]{ElBadry2024gaiamock}
{El-Badry}, K., Lam, C., Holl, B., {et~al.} 2024{\natexlab{a}}, OJAp, 7,
  \dodoi{10.33232/001c.125461}

\bibitem[{{El-Badry} {et~al.}(2026{\natexlab{a}}){El-Badry}, Latham, Rix,
  {et~al.}}]{ElBadry2026}
{El-Badry}, K., Latham, D.~W., Rix, H.-W., {et~al.} 2026{\natexlab{a}}, OJAp,
  9, \dodoi{10.33232/001c.172274}

\bibitem[{{El-Badry} {et~al.}(2023{\natexlab{a}}){El-Badry}, Rix, Cendes,
  {et~al.}}]{ElBadry2023BH2}
{El-Badry}, K., Rix, H.-W., Cendes, Y., {et~al.} 2023{\natexlab{a}}, MNRAS,
  521, 4323, \dodoi{10.1093/mnras/stad799}

\bibitem[{{El-Badry} {et~al.}(2026{\natexlab{b}}){El-Badry}, Rix, Lam,
  Yamaguchi, {et~al.}}]{ElBadry2026open}
{El-Badry}, K., Rix, H.-W., Lam, C.~Y., Yamaguchi, N., {et~al.}
  2026{\natexlab{b}}, arXiv e-prints, arXiv:2612.30798

\bibitem[{{El-Badry} {et~al.}(2024{\natexlab{b}}){El-Badry}, Rix, Latham,
  {et~al.}}]{ElBadry2024NS}
{El-Badry}, K., Rix, H.-W., Latham, D.~W., {et~al.} 2024{\natexlab{b}}, OJAp,
  7, \dodoi{10.33232/001c.121261}

\bibitem[{{El-Badry} {et~al.}(2023{\natexlab{b}}){El-Badry}, Rix, Quataert,
  {et~al.}}]{ElBadry2023BH1}
{El-Badry}, K., Rix, H.-W., Quataert, E., {et~al.} 2023{\natexlab{b}}, MNRAS,
  518, 1057, \dodoi{10.1093/mnras/stac3140}

\bibitem[{{El-Badry} {et~al.}(2026{\natexlab{c}}){El-Badry}, Rix, Whitebook,
  Shariat, {et~al.}}]{ElBadry2026long}
{El-Badry}, K., Rix, H.-W., Whitebook, S., Shariat, C., {et~al.}
  2026{\natexlab{c}}, arXiv e-prints, arXiv:2612.41239

\bibitem[{{ESA}(2026{\natexlab{a}})}]{GaiaDR4Web}
{ESA}. 2026{\natexlab{a}}, {Gaia DR4} content and release pages,
  \url{https://www.cosmos.esa.int/web/gaia/dr4},
  \url{https://www.cosmos.esa.int/web/gaia/data-release-4}, accessed 29
  December 2026

\bibitem[{{ESA}(2026{\natexlab{b}})}]{GaiaDR4KnownIssues}
---. 2026{\natexlab{b}}, Known issues with {Gaia} {Data Release 4}: missing
  proper motion and parallax for nearly 3 million binary sources in table
  gaia\_source, \url{https://www.cosmos.esa.int/web/gaia/dr4-known-issues},
  published 2 December 2026, accessed 9 December 2026

\bibitem[{Ferrer-Ch{\'a}vez {et~al.}(2021)Ferrer-Ch{\'a}vez, Wang, \&
  Blunt}]{FerrerChavez2021}
Ferrer-Ch{\'a}vez, R., Wang, J.~J., \& Blunt, S. 2021, AJ, 161, 241,
  \dodoi{10.3847/1538-3881/abf0a8}

\bibitem[{Frank \& Wolfe(1956)}]{FrankWolfe1956}
Frank, M., \& Wolfe, P. 1956, Naval Research Logistics Quarterly, 3, 95,
  \dodoi{10.1002/nav.3800030109}

\bibitem[{{Gaia Collaboration} {et~al.}(2023{\natexlab{a}}){Gaia
  Collaboration}, Arenou, Babusiaux, {et~al.}}]{Arenou2023}
{Gaia Collaboration}, Arenou, F., Babusiaux, C., {et~al.} 2023{\natexlab{a}},
  A\&A, 674, A34, \dodoi{10.1051/0004-6361/202243782}

\bibitem[{{Gaia Collaboration} {et~al.}(2018){Gaia Collaboration}, Babusiaux,
  {et~al.}}]{Babusiaux2018}
{Gaia Collaboration}, Babusiaux, C., {et~al.} 2018, A\&A, 616, A10,
  \dodoi{10.1051/0004-6361/201832843}

\bibitem[{{Gaia Collaboration} {et~al.}(2026){Gaia Collaboration}, Mazeh,
  Panuzzo, Holl, {et~al.}}]{GaiaMazeh2026}
{Gaia Collaboration}, Mazeh, T., Panuzzo, P., Holl, B., {et~al.} 2026, arXiv
  e-prints, arXiv:2612.04279

\bibitem[{{Gaia Collaboration} {et~al.}(2024){Gaia Collaboration}, Panuzzo,
  Mazeh, {et~al.}}]{Panuzzo2024}
{Gaia Collaboration}, Panuzzo, P., Mazeh, T., {et~al.} 2024, A\&A, 686, L2,
  \dodoi{10.1051/0004-6361/202449763}

\bibitem[{{Gaia Collaboration} {et~al.}(2016){Gaia Collaboration}, Prusti,
  {et~al.}}]{GaiaPrusti2016}
{Gaia Collaboration}, Prusti, T., {et~al.} 2016, A\&A, 595, A1,
  \dodoi{10.1051/0004-6361/201629272}

\bibitem[{{Gaia Collaboration} {et~al.}(2023{\natexlab{b}}){Gaia
  Collaboration}, Vallenari, {et~al.}}]{GaiaVallenari2023}
{Gaia Collaboration}, Vallenari, A., {et~al.} 2023{\natexlab{b}}, A\&A, 674,
  A1, \dodoi{10.1051/0004-6361/202243940}

\bibitem[{{Gaia DPAC}(2026)}]{GaiaDR4Doc}
{Gaia DPAC}. 2026, {Gaia DR4} documentation release 1.0, Sect.~25.3.1:
  epoch\_astrometry, ESA,
  \url{https://gea.esac.esa.int/archive/documentation/GDR4/Gaia_archive/chap_datamodel/sec_dm_astrometry/ssec_dm_epoch_astrometry.html},
  accessed 9 December 2026

\bibitem[{{Gaia DPAC CU9}(2026)}]{GaiaDR4DataModel}
{Gaia DPAC CU9}. 2026, {Gaia DR4} draft data model (pre-release), ESA, 26 June
  2026, \url{https://www.cosmos.esa.int/web/gaia/dr4-prerelease}

\bibitem[{Ginsburg {et~al.}(2019)Ginsburg, Sip{\H{o}}cz, Brasseur,
  {et~al.}}]{Ginsburg2019}
Ginsburg, A., Sip{\H{o}}cz, B.~M., Brasseur, C.~E., {et~al.} 2019, AJ, 157, 98,
  \dodoi{10.3847/1538-3881/aafc33}

\bibitem[{Green {et~al.}(2019)Green, Schlafly, Zucker, Speagle, \&
  Finkbeiner}]{Green2019}
Green, G.~M., Schlafly, E., Zucker, C., Speagle, J.~S., \& Finkbeiner, D. 2019,
  ApJ, 887, 93, \dodoi{10.3847/1538-4357/ab5362}

\bibitem[{Gross \& Vitells(2010)}]{GrossVitells2010}
Gross, E., \& Vitells, O. 2010, European Physical Journal C, 70, 525,
  \dodoi{10.1140/epjc/s10052-010-1470-8}

\bibitem[{Guerriero {et~al.}(2026)Guerriero, Penoyre, \& Brown}]{Guerriero2026}
Guerriero, F., Penoyre, Z., \& Brown, A. G.~A. 2026, MNRAS, 548, stag654,
  \dodoi{10.1093/mnras/stag654}

\bibitem[{Halbwachs {et~al.}(2023)Halbwachs, Pourbaix, Arenou,
  {et~al.}}]{Halbwachs2023}
Halbwachs, J.-L., Pourbaix, D., Arenou, F., {et~al.} 2023, A\&A, 674, A9,
  \dodoi{10.1051/0004-6361/202243969}

\bibitem[{Harris {et~al.}(2020)Harris, Millman, van~der Walt,
  {et~al.}}]{Harris2020}
Harris, C.~R., Millman, K.~J., van~der Walt, S.~J., {et~al.} 2020, Nature, 585,
  357, \dodoi{10.1038/s41586-020-2649-2}

\bibitem[{Hern{\'a}ndez {et~al.}(2026)Hern{\'a}ndez, Lindegren, Klioner,
  Bastian, Bombrun, {et~al.}}]{Hernandez2026astro}
Hern{\'a}ndez, J., Lindegren, L., Klioner, S., {et~al.} 2026, arXiv e-prints,
  arXiv:2612.03167

\bibitem[{Hobbs(2026)}]{Hobbs2026}
Hobbs, D. 2026, arXiv e-prints, arXiv:2611.13770

\bibitem[{Holl {et~al.}(2023{\natexlab{a}})Holl, Fabricius, Portell, Lindegren,
  {et~al.}}]{Holl2023scan}
Holl, B., Fabricius, C., Portell, J., Lindegren, L., {et~al.}
  2023{\natexlab{a}}, A\&A, 674, A25, \dodoi{10.1051/0004-6361/202245353}

\bibitem[{Holl {et~al.}(2023{\natexlab{b}})Holl, Sozzetti, Sahlmann,
  {et~al.}}]{Holl2023}
Holl, B., Sozzetti, A., Sahlmann, J., {et~al.} 2023{\natexlab{b}}, A\&A, 674,
  A10, \dodoi{10.1051/0004-6361/202244161}

\bibitem[{Hunter(2007)}]{Hunter2007}
Hunter, J.~D. 2007, Computing in Science \& Engineering, 9, 90,
  \dodoi{10.1109/MCSE.2007.55}

\bibitem[{Jaggi(2013)}]{Jaggi2013}
Jaggi, M. 2013, in Proceedings of Machine Learning Research, Vol.~28,
  Proceedings of the 30th International Conference on Machine Learning (PMLR),
  427--435.
\newblock \url{https://proceedings.mlr.press/v28/jaggi13.html}

\bibitem[{Kervella {et~al.}(2022)Kervella, Arenou, \&
  Th{\'e}venin}]{Kervella2022}
Kervella, P., Arenou, F., \& Th{\'e}venin, F. 2022, A\&A, 657, A7,
  \dodoi{10.1051/0004-6361/202142146}

\bibitem[{Lammers \& Winn(2026)}]{LammersWinn2026}
Lammers, C., \& Winn, J.~N. 2026, AJ, 171, 18, \dodoi{10.3847/1538-3881/ae21de}

\bibitem[{Liao {et~al.}(2026)Liao, Xu, Wu, Ding, Zhu, Wen, \& Qi}]{Liao2026}
Liao, S., Xu, Q., Wu, Q., {et~al.} 2026, arXiv e-prints, arXiv:2612.07042

\bibitem[{Lindegren {et~al.}(2021)Lindegren, Klioner, Hern{\'a}ndez, Bombrun,
  Ramos-Lerate, {et~al.}}]{Lindegren2021astro}
Lindegren, L., Klioner, S.~A., Hern{\'a}ndez, J., {et~al.} 2021, A\&A, 649, A2,
  \dodoi{10.1051/0004-6361/202039709}

\bibitem[{Lindegren {et~al.}(2012)Lindegren, Lammers, Hobbs, O'Mullane,
  Bastian, \& Hern{\'a}ndez}]{Lindegren2012}
Lindegren, L., Lammers, U., Hobbs, D., {et~al.} 2012, A\&A, 538, A78,
  \dodoi{10.1051/0004-6361/201117905}

\bibitem[{Lucy(2014{\natexlab{a}})}]{Lucy2014a}
Lucy, L.~B. 2014{\natexlab{a}}, A\&A, 563, A126,
  \dodoi{10.1051/0004-6361/201322649}

\bibitem[{Lucy(2014{\natexlab{b}})}]{Lucy2014b}
---. 2014{\natexlab{b}}, A\&A, 565, A37, \dodoi{10.1051/0004-6361/201423661}

\bibitem[{MacKinnon \& Webb(2017)}]{MacKinnonWebb2017}
MacKinnon, J.~G., \& Webb, M.~D. 2017, Journal of Applied Econometrics, 32,
  233, \dodoi{10.1002/jae.2508}

\bibitem[{Mapelli {et~al.}(2026{\natexlab{a}})Mapelli, {Mar{\'\i}n Pina},
  Rinaldi, Sgalletta, {et~al.}}]{Mapelli2026kicks}
Mapelli, M., {Mar{\'\i}n Pina}, D., Rinaldi, S., Sgalletta, C., {et~al.}
  2026{\natexlab{a}}, arXiv e-prints, arXiv:2612.19351

\bibitem[{Mapelli {et~al.}(2026{\natexlab{b}})Mapelli, Sgalletta,
  {M{\"u}ller-Horn}, {et~al.}}]{Mapelli2026}
Mapelli, M., Sgalletta, C., {M{\"u}ller-Horn}, J., {et~al.} 2026{\natexlab{b}},
  A\&A, 713, A58, \dodoi{10.1051/0004-6361/202660419}

\bibitem[{Mar{\'i}n~Pina {et~al.}(2026)Mar{\'i}n~Pina, Mapelli, Iorio, \&
  Sgalletta}]{MarinPina2026}
Mar{\'i}n~Pina, D., Mapelli, M., Iorio, G., \& Sgalletta, C. 2026, arXiv
  e-prints, arXiv:2610.18601

\bibitem[{Mashian \& Loeb(2017)}]{MashianLoeb2017}
Mashian, N., \& Loeb, A. 2017, MNRAS, 470, 2611, \dodoi{10.1093/mnras/stx1410}

\bibitem[{Mouzykantskii {et~al.}(2026)Mouzykantskii, Kaczmarek, \&
  Belokurov}]{Mouzykantskii2026}
Mouzykantskii, T., Kaczmarek, Z., \& Belokurov, V. 2026, arXiv e-prints,
  arXiv:2612.29369

\bibitem[{Nagarajan {et~al.}(2026)Nagarajan, {El-Badry}, Bobrick, Iorio,
  Molina, Vos, {et~al.}}]{Nagarajan2026}
Nagarajan, P., {El-Badry}, K., Bobrick, A., {et~al.} 2026, PASP, 138, 044205,
  \dodoi{10.1088/1538-3873/ae5f48}

\bibitem[{Nagarajan {et~al.}(2025)Nagarajan, {El-Badry}, Chawla, Di~Carlo,
  Breivik, Rodriguez, Agrawal, Delfavero, \& Chatterjee}]{Nagarajan2025}
Nagarajan, P., {El-Badry}, K., Chawla, C., {et~al.} 2025, PASP, 137, 044202,
  \dodoi{10.1088/1538-3873/adc839}

\bibitem[{Nasution(2026)}]{Nasution2026}
Nasution, M. I.~K. 2026, A simulation-calibrated companion detector meets real
  {Gaia} {DR4} epoch astrometry: a 13-fold false-alarm excess and the detection
  yield it costs, Zenodo preprint, \dodoi{10.5281/zenodo.25345425}

\bibitem[{Pearce {et~al.}(2015)Pearce, Wyatt, \& Kennedy}]{Pearce2015}
Pearce, T.~D., Wyatt, M.~C., \& Kennedy, G.~M. 2015, MNRAS, 448, 3679,
  \dodoi{10.1093/mnras/stv252}

\bibitem[{Pecaut \& Mamajek(2013)}]{PecautMamajek2013}
Pecaut, M.~J., \& Mamajek, E.~E. 2013, ApJS, 208, 9,
  \dodoi{10.1088/0067-0049/208/1/9}

\bibitem[{Penoyre {et~al.}(2022)Penoyre, Belokurov, \& Evans}]{Penoyre2022}
Penoyre, Z., Belokurov, V., \& Evans, N.~W. 2022, MNRAS, 513, 2437,
  \dodoi{10.1093/mnras/stac959}

\bibitem[{Penoyre {et~al.}(2020)Penoyre, Belokurov, Evans, Everall, \&
  Koposov}]{Penoyre2020}
Penoyre, Z., Belokurov, V., Evans, N.~W., Everall, A., \& Koposov, S.~E. 2020,
  MNRAS, 495, 321, \dodoi{10.1093/mnras/staa1148}

\bibitem[{Price-Whelan {et~al.}(2017)Price-Whelan, Hogg, Foreman-Mackey,
  {et~al.}}]{PriceWhelan2017}
Price-Whelan, A.~M., Hogg, D.~W., Foreman-Mackey, D., {et~al.} 2017, ApJ, 837,
  20, \dodoi{10.3847/1538-4357/aa5e50}

\bibitem[{Ranalli {et~al.}(2018)Ranalli, Hobbs, \& Lindegren}]{Ranalli2018}
Ranalli, P., Hobbs, D., \& Lindegren, L. 2018, A\&A, 614, A30,
  \dodoi{10.1051/0004-6361/201730921}

\bibitem[{Scaringi {et~al.}(2026)Scaringi, Groot, Knigge, Munday, \&
  O'Brien}]{Scaringi2026}
Scaringi, S., Groot, P.~J., Knigge, C., Munday, J., \& O'Brien, K. 2026, arXiv
  e-prints, arXiv:2612.39784

\bibitem[{Schlafly \& Finkbeiner(2011)}]{SchlaflyFinkbeiner2011}
Schlafly, E.~F., \& Finkbeiner, D.~P. 2011, ApJ, 737, 103,
  \dodoi{10.1088/0004-637X/737/2/103}

\bibitem[{Schlegel {et~al.}(1998)Schlegel, Finkbeiner, \& Davis}]{SFD1998}
Schlegel, D.~J., Finkbeiner, D.~P., \& Davis, M. 1998, ApJ, 500, 525,
  \dodoi{10.1086/305772}

\bibitem[{Shahaf {et~al.}(2023)Shahaf, Bashi, Mazeh, {et~al.}}]{Shahaf2023}
Shahaf, S., Bashi, D., Mazeh, T., {et~al.} 2023, MNRAS, 518, 2991,
  \dodoi{10.1093/mnras/stac3290}

\bibitem[{Shahaf {et~al.}(2026{\natexlab{a}})Shahaf, {El-Badry}, Rix,
  Betancourt, Fouesneau, Lam, {et~al.}}]{Shahaf2026BH42}
Shahaf, S., {El-Badry}, K., Rix, H.-W., {et~al.} 2026{\natexlab{a}}, arXiv
  e-prints, arXiv:2612.41350

\bibitem[{Shahaf {et~al.}(2026{\natexlab{b}})Shahaf, Hallakoun, Binnenfeld,
  M{\"u}ller-Horn, Rix, Mazeh, {et~al.}}]{Shahaf2026}
Shahaf, S., Hallakoun, N., Binnenfeld, A., {et~al.} 2026{\natexlab{b}}, arXiv
  e-prints, arXiv:2612.15890

\bibitem[{Shahaf {et~al.}(2019)Shahaf, Mazeh, Faigler, \& Holl}]{Shahaf2019}
Shahaf, S., Mazeh, T., Faigler, S., \& Holl, B. 2019, MNRAS, 487, 5610,
  \dodoi{10.1093/mnras/stz1636}

\bibitem[{Shikauchi {et~al.}(2022)Shikauchi, Tanikawa, \&
  Kawanaka}]{Shikauchi2022}
Shikauchi, M., Tanikawa, A., \& Kawanaka, N. 2022, ApJ, 928, 13,
  \dodoi{10.3847/1538-4357/ac5329}

\bibitem[{Shui {et~al.}(2026)Shui, Xu, Baycroft, Wu, \& Lai}]{Shui2026}
Shui, Q.-C., Xu, X.-T., Baycroft, T.~A., Wu, Y., \& Lai, D. 2026, arXiv
  e-prints, arXiv:2612.15148

\bibitem[{Simon {et~al.}(2026)Simon, Lam, {El-Badry}, {et~al.}}]{Simon2026}
Simon, J.~D., Lam, C.~Y., {El-Badry}, K., {et~al.} 2026, ApJ, 1007, 160,
  \dodoi{10.3847/1538-4357/ae7e8a}

\bibitem[{Speagle(2020)}]{Speagle2020}
Speagle, J.~S. 2020, MNRAS, 493, 3132, \dodoi{10.1093/mnras/staa278}

\bibitem[{Tenachi {et~al.}(2026)Tenachi, Ibata, Ferrone, \&
  Shankar}]{Tenachi2026}
Tenachi, W., Ibata, R., Ferrone, S., \& Shankar, A. 2026, arXiv e-prints,
  arXiv:2612.33435

\bibitem[{Thompson {et~al.}(2026)Thompson, Blakely, Xuan,
  {et~al.}}]{Thompson2026}
Thompson, W., Blakely, D., Xuan, J.~W., {et~al.} 2026, AJ, 172, 53,
  \dodoi{10.3847/1538-3881/ae64ed}

\bibitem[{Uhlenbeck \& Ornstein(1930)}]{UhlenbeckOrnstein1930}
Uhlenbeck, G.~E., \& Ornstein, L.~S. 1930, Physical Review, 36, 823,
  \dodoi{10.1103/PhysRev.36.823}

\bibitem[{Vergely {et~al.}(2022)Vergely, Lallement, \& Cox}]{Vergely2022}
Vergely, J.-L., Lallement, R., \& Cox, N. L.~J. 2022, A\&A, 664, A174,
  \dodoi{10.1051/0004-6361/202243319}

\bibitem[{Virtanen {et~al.}(2020)Virtanen, Gommers, Oliphant,
  {et~al.}}]{Virtanen2020}
Virtanen, P., Gommers, R., Oliphant, T.~E., {et~al.} 2020, Nature Methods, 17,
  261, \dodoi{10.1038/s41592-019-0686-2}

\bibitem[{Wen \& Liao(2026)}]{Wen2026}
Wen, S., \& Liao, S. 2026, arXiv e-prints, arXiv:2612.06390

\bibitem[{Wilks(1938)}]{Wilks1938}
Wilks, S.~S. 1938, Annals of Mathematical Statistics, 9, 60,
  \dodoi{10.1214/aoms/1177732360}

\bibitem[{Wu {et~al.}(2026)Wu, Li, \& Liu}]{Wu2026}
Wu, Y., Li, J., \& Liu, C. 2026, arXiv e-prints, arXiv:2612.46865

\bibitem[{Yahalomi {et~al.}(2026)Yahalomi, Price-Whelan, Speedie, Thompson,
  Bedell, Ramirez~Delgado, Behmard, Binnenfeld, Blakely, Brown, Casey, Dong,
  Do~{\'O}, Lammers, Shariat, \& Winn}]{Yahalomi2026}
Yahalomi, D.~A., Price-Whelan, A.~M., Speedie, J., {et~al.} 2026, arXiv
  e-prints, arXiv:2611.06915

\bibitem[{Yamaguchi {et~al.}(2018)Yamaguchi, Kawanaka, Bulik, \&
  Piran}]{Yamaguchi2018}
Yamaguchi, M.~S., Kawanaka, N., Bulik, T., \& Piran, T. 2018, ApJ, 861, 21,
  \dodoi{10.3847/1538-4357/aac5ec}

\bibitem[{Zhou \& Gu(2026)}]{ZhouGu2026}
Zhou, J., \& Gu, W.-M. 2026, arXiv e-prints, arXiv:2612.21716

\end{thebibliography}

\end{document}